\documentclass[english,13pt]{article}
\usepackage[T1]{fontenc}
\usepackage[latin1]{inputenc}

\usepackage{geometry}
\usepackage{float}
\usepackage{mathrsfs}
\usepackage{amsmath}
\usepackage{amssymb}
\usepackage{graphicx}
\usepackage{booktabs}
\usepackage{bbm}
\usepackage{hyperref}
\hypersetup{
    colorlinks=true,
    linkcolor=blue,
    filecolor=magenta,      
    urlcolor=cyan,
    citecolor = red,
}
\usepackage{placeins}
\usepackage{multirow}
\usepackage{appendix}

\makeatletter

\usepackage{algorithm,algpseudocode}

\usepackage{amsthm}

\usepackage{mathrsfs}

\usepackage{amsfonts}

\usepackage{epsfig}

\usepackage{bm}

\usepackage{mathrsfs}

\usepackage{enumerate}

\numberwithin{equation}{section}

\@ifundefined{definecolor}{\@ifundefined{definecolor}
 {\@ifundefined{definecolor}
 {\usepackage{color}}{}
}{}
}{}

\usepackage{subfig}\usepackage[all]{xy}

\newtheorem{rem}{Remark}[section]

\newcounter{hypA}

\newcounter{hypB}

\newcounter{hypD}
\newenvironment{hypD}{%
  \par\medskip
  \refstepcounter{hypD}%
  \noindent\textbf{(Assumption~\arabic{hypD})}\quad
}{\par\medskip}

\usepackage{babel}\date{}

\usepackage{babel}

\makeatother

\usepackage{babel}

\newcommand{\be}{\begin{equation}}
\newcommand{\ee}{\end{equation}}

\usepackage{mathtools}

\begin{document}

\begin{center}

{\Large \textbf{Multilevel Markov Chain Monte Carlo for a Class of Partially Observed Diffusions with Noiseless Observations}}

\vspace{0.5cm}

BY RICCARDO SAPORITI$^{1}$, FABIO NOBILE$^{1}$ \& AJAY JASRA$^{2}$

{\footnotesize $^{1}$EPFL, MA B2 435 (B\^atiment MA), Station 8, 1015, Lausanne, Switzerland.} \\
{\footnotesize $^{2}$
Computing and Mathematical Sciences Division,  Mohamed Bin Zayed University\\ of Artificial Intelligence,  Abu Dhabi,
UAE.
}\\
{\footnotesize E-Mail:\,} \texttt{\emph{\footnotesize riccardo.saporiti@epfl.ch; 
fabio.nobile@epfl.ch; Ajay.Jasra@mbzuai.ac.ae}}

\end{center}

\begin{abstract}
In this paper, we consider Bayesian estimation of   
partially observed diffusions and associated parameters when the data are observed at regular and low-frequency time intervals as linear and noiseless functions of the diffusion at the given time point.  This problem is particularly challenging because it constrains the diffusion process, at observation times, to particular manifolds defined by the noiseless data.  Moreover, in most applications one must also time-discretize the diffusion process, further complicating matters.  Using the particle filter of \cite{zhu2},  we develop new multilevel Markov chain Monte Carlo 
algorithms to estimate expectations of the posterior distribution.  
We conjecture that to achieve a mean-square error in estimation of $\mathcal{O}(\epsilon^2)$ for $\epsilon>0$, the computational effort required is $\mathcal{O}(\epsilon^{-2}\log(\epsilon)^2)$. Several numerical examples support this claim.
\end{abstract}

\section{Introduction}

In this article, we consider the Bayesian static parameter and state estimation problem for partially observed diffusions, with observations made at regular, discrete times. We focus, in particular, on the case where the data are \emph{linear} and \emph{noiseless} functions of the diffusion.  These problems
are important in many applications where the signal dynamics (diffusion process) strongly drive the data; several general applications of this problem can be found in \cite{app1,app2,app3}.

The Bayesian inference problem in this case has several challenges, which include the fact that,  at observation times, the diffusion process is constrained to a manifold that is defined by the data and that,  in many applications of practical interest, the stochastic differential equation (SDE) that defines the diffusion process cannot be solved explicitly,  leading to a time discretization bias.  In addition to these concerns, the posterior density, even after time discretization of the SDE, is only available up to a normalizing constant, lies in a high-dimensional space, and may be multimodal or contain many strongly correlated pairs of random variables.  This problem thus requires rather sophisticated, simulation-based tools such as those based upon Markov chain Monte Carlo (MCMC).

There are by now many efficient and interesting contributions to the literature of MCMC associated with partially observed diffusions, which include, but are certainly not limited to \cite{diff_bridge,Golightly2022,10.1111/rssb.12497,jasra_bpe_sde,jasra2025bayesianinferencenonsynchronouslyobserved,mider,stanton,whitaker}.  Several of these methods are based on particle filter (PF) methodology, and others focus on designing MCMC methods on manifolds, of which \cite{10.1111/rssb.12497} is a good example.
Despite this stellar work, none of the listed methods can optimally address the problem of interest as we now describe.  MCMC techniques are a class of Monte Carlo methods and, under certain assumptions, have variance and bias properties that scale as $\mathcal{O}(N^{-1})$ with $N$ the number of simulated samples.
For the variance, see, for instance, \cite{jasra_bpe_sde} and the references therein; for the bias, one can use standard arguments and the results in \cite{meyn}. Then, to achieve a mean square error (MSE) of $\mathcal{O}(\epsilon^2)$, $\epsilon>0$, the best possible computational effort is $\mathcal{O}(\epsilon^{-2})$.  In the problem of interest,  to the best of our knowledge, one of the few classes of existing methods that is applicable is given by manifold MCMC approaches,  of which \cite{10.1111/rssb.12497} is an example. Still, due to time-discretization bias,  these methods would scale as $\mathcal{O}(\epsilon^{-3})$ or $\mathcal{O}(\epsilon^{-2.5})$ (depending on the time-discretization method) in computational cost.  A natural remedy to this is to use the well-known multilevel Monte Carlo (MLMC) method \cite{Giles2008mlmc,giles1}.

MLMC employs multiple time discretizations (hereafter called levels) via a telescoping identity to reduce computational effort while achieving a predefined MSE. 
To be more precise, using the notation that will be adopted later on, the MLMC formula to compute the posterior expectation of a real-valued function $\varphi$ reads 
$$
\pi_T^{\star,[L]}(\varphi) = \pi_T^{\star,[0]}(\varphi) + \sum_{l=1}^L \left\{
\pi_T^{\star,[l]}(\varphi) - \pi_T^{\star,[l-1]}(\varphi)
\right\},
$$
where $\pi_T^{\star,[l]}(\varphi)$ represents the expectation of $\varphi$ w.r.t. the probability measure associated with the time discretization (TD) at level $l$. The terms in the summation, which represent the differences in expectation at consecutive TD levels, are approximated by sampling coupled diffusions.
If the TDs and the number of samples per level are chosen appropriately, it is possible to achieve optimal computational costs. We refer the reader to \cite{diff_bridge,Giles2008mlmc,giles1,jasra_bpe_sde,jasra2025bayesianinferencenonsynchronouslyobserved,ml_rev} for several MLMC methods and associated details.

In this article, we develop a novel multilevel MCMC algorithm for joint state-parameter estimation of partially observed diffusions from discrete-time low-frequency observations that are linear and noise-free functions of the diffusion.
The methodology we develop is rooted in several methods, which we now describe.  Our starting point is the class of multilevel MCMC algorithms for data observed with noise; e.g., ~\cite {diff_bridge,jasra_bpe_sde}.  These latter algorithms are intrinsically based on PF and multilevel PF approaches \cite{iguchi,mlpf,anti_mlpf}.  However, none of the employed PFs are suitable for noiseless (or even low-noise) observation sequences, since the distribution of the observation noise degenerates to a Dirac measure in the noiseless limit.  A solution to this latter problem has been developed in \cite{zhu2}, which proposes a single-level particle filter for state (only) estimation. We aim to leverage this work to build single-level and multilevel MCMC algorithms for joint Bayesian parameter-state estimation in the spirit of ~\cite {diff_bridge,jasra_bpe_sde}.

The main contributions of this article are as follows:
\begin{itemize}
\item{Based on the PF method of \cite{zhu2} we develop 
single-level and bi-level conditional particle filters for the class of problems under study.  The method combines the works of \cite{diff_bridge,jasra_bpe_sde,zhu2} to yield conditional particle filters (CPFs) that allow backward sampling and are robust to time discretization and low noise. By combining CPFs with Metropolis-Hastings updates, we propose an algorithm to sample from the posterior distribution.}
\item{We adopt the CPFs for multilevel MCMC. The methodology applies to elliptic diffusion processes with state dependent diffusion coefficient.}
\item{We provide theoretical insights into why one only needs a computational effort of  $\mathcal{O}(\epsilon^{-2}\log(\epsilon)^2)$ to achieve an MSE of  $\mathcal{O}(\epsilon^2)$.}
\item{The numerical experiments are consistent with the predicted complexity.}
\end{itemize}
Some of the points mentioned above deserve further clarification.  In the first bullet point, the main idea is to leverage %
the PF of \cite{zhu2} and show how it can be extended to the multilevel setting; this essentially broadens the techniques presented in \cite{jasra_bpe_sde} to noiseless observations.  Since the approach in \cite{zhu2} is effective in low-noise regimes (as discussed in that article), our methodology is also applicable to low-noise problems. 
In the third bullet point, because the ideas are closely related to \cite{diff_bridge,jasra_bpe_sde}, the mathematical analysis remains largely the same; thus, we provide only theoretical motivation for the conjectured result.

This article is structured as follows.  In Section \ref{sec:noise_ml_model}, we detail the model of interest.  In Section \ref{sec:noise_ml_comp}, we present our computational method and provide theoretical guidelines.  Section \ref{sec:noise_ml_numerics} presents our numerical results for different SDEs.

\section{Mathematical Model}\label{sec:noise_ml_model}

\subsection{Diffusion Process}

We consider the following diffusion process for $t\in[0,T]$:
\begin{equation}\label{eq:diff}
dX_t = \mu_{\theta}(X_t)dt + \sigma_{\theta}(X_t) dW_t,
\end{equation}
where $X_t\in\mathbb{R}^{d_x}$,  $\theta\in\mathbb{R}^{d_{\theta}}$,  $\mu:\mathbb{R}^{d_x}\times\mathbb{R}^{d_{\theta}}\rightarrow\mathbb{R}^{d_x}$,  $\sigma:\mathbb{R}^{d_x}\times\mathbb{R}^{d_{\theta}}\rightarrow\mathbb{R}^{d_x\times d_x}$, $X_0=x_0$ is known and $\{W_t\}_{t\in[0,T]}$ is a $d_x-$dimensional Brownian motion.  

We make the following assumption, for which we need some notation.
Let $\mathcal{C}^{2}(\mathbb{R}^{d_x},\mathbb{R})$ be the collection of twice continuously differentiable functions mapping $\mathbb{R}^{d_x}$ to $\mathbb{R}$. 
For a vector $x$ we denote the $j^{\text{th}}-$component as $x^j$ 
and the Euclidean norm as $\|x\|$
and for a matrix $x$
we denote the $(j,k)^{\text{th}}-$component as $x^{j,k}$. 
\begin{hypD}\label{ass:d1}
For every $\theta\in\mathbb{R}^{d_{\theta}}$ we have:
\begin{enumerate}
\item{For $(j,k)\in\{1,\dots,d_x\}^2$,  $\mu_{\theta}^j\in \mathcal{C}^{2}(\mathbb{R}^{d_x},\mathbb{R})$  
and $\sigma_{\theta}^{j,k}\in \mathcal{C}^{2}(\mathbb{R}^{d_x},\mathbb{R})$.}
\item{$\Sigma_{\theta}(x)=\sigma_{\theta}(x)\sigma_{\theta}(x)^{\top}$ is positive definite for every $x\in\mathbb{R}^{d_x}$.}
\item{There exists a constant $C_\theta<+\infty$ such that $|\mu_{\theta}^j(x)-\mu_{\theta}^j(x')|+|
\sigma_{\theta}^{j,k}(x)-\sigma_{\theta}^{j,k}(x')|\leq C_\theta\|x-x'\|$ for every $(x,x')\in\mathbb{R}^{2d_x}$,
$(j,k)\in\{1,\dots,d_x\}^2$.}
\end{enumerate}
\end{hypD}

\subsection{Observation Process and Posterior}

The diffusion process will not be directly observed; instead, we consider observations at discrete times.  For notational simplicity,  we set the observation times at regular unit times; modifications to irregular or non-unit observation times are simply a matter of notational complication.  
The observations will be taken as:
\begin{equation}\label{eq:noise_obs}
Y_n  = A_n X_n, \quad \text{for $n\in\{1,\dots,T\}$ with $T\in\mathbb{N}$},
\end{equation}
where,  $Y_n\in\mathbb{R}^{d_y}$,  $1\leq d_y < d_x$ and $A_n\in\mathbb{R}^{d_y\times d_x}$ is of full row rank.

\begin{rem}\label{rem:low_noise}
We note that the methodology to be developed can also be used for the case in which 
$$
Y_n  = A_n X_n + \Delta^{1/2}\epsilon_n \\
$$
where,  in addition to the description of \eqref{eq:noise_obs},  $\epsilon_n\in\mathbb{R}^{d_y}$ are a sequence of independent noises with positive Lebesgue density $p_n$ and $\Delta> 0$ (but `small').  This case would introduce only notational changes in the sequel.  Indeed, as noted in \cite{zhu2},  one of the main reasons for investigating the noiseless observation case is to ensure that the low-noise case can also be addressed.  \cite{zhu2} shows that for particle filter (PF) algorithms,  the properties of a PF in the low-noise regime can inherit those of the noiseless observation case; this was also shown for (sequential) MCMC algorithms in \cite{zhu1}.
\end{rem}

For any $n\in\{1,\dots,T\}$ and $z\in\mathbb{R}^{d_x-d_y}$, we define
\begin{equation}\label{eq:noise_ml_random_variation}
    u_n^{\star}(z) = x_n^{\star} + V_n z,
\end{equation}
where $x_n^{\star}$ is any fixed solution to the equation $y_n=A_n x$. 
The matrix $V_n\in \mathbb{R}^{d_x\times(d_x-d_y)}$ is such that its columns form a basis of the kernel of $A_n$, defined as
$\text{ker}(A_n)=\{x\in\mathbb{R}^{d_x}:A_nx = 0\}$. We also use the convention that $u_0^{\star}(z)=x_0$ for any $z\in \mathbb{R}^{d_x-d_y}$.
Importantly, for all $z\in\mathbb{R}^{d_x-d_y}$, $y_n=A_nu_n^{\star}(z)$. Thus, the parametrization \eqref{eq:noise_ml_random_variation} enables us to define a posterior distribution with respect to the Lebesgue measure, which can be targeted using particle-filter techniques and Metropolis-Hastings proposals,  which is our intention.
Let $\nu(\theta)$ be a positive (Lebesgue) prior probability density on the unknown parameter.  Then we can write the posterior probability measure of interest in the following form, for  $z_{1:T}\in\mathbb{R}^{T(d_x-d_y)}$ 
\begin{equation}\label{eq:post_cont}
\pi_T^{\star}(dz_{1:T},d\theta) \propto \left\{\prod_{k=1}^T
f_{\theta,k-1,k}(u_k^{\star}(z_k)|u_{k-1}^{\star}(z_{k-1}))\lambda_{d_x-d_y}(dz_k)\right\}\nu(\theta)
\lambda_{d_{\theta}}(d\theta),
\end{equation}
where, for a fixed parameter $\theta$, $f_{\theta,k-1,k}(\cdot|\cdot)$ denotes the transition probability density function of the diffusion process \eqref{eq:diff}, and
$\lambda_{d}$ for $d\in\mathbb{N}$ is the $d-$dimensional Lebesgue measure.
This formula is justified by following \cite{zhu1,zhu2}
to obtain the posterior distribution of $X_{1:T}$, conditional on $\theta$, w.r.t. the Riemannian measure. 
Since the constraints \eqref{eq:noise_obs} are linear, the parametrization \eqref{eq:noise_ml_random_variation} identifies the corresponding Riemannian measure with the Lebesgue measure on $\mathbb{R}^{d_x-d_y}$ up to the constant multiplicative factor $\sqrt{\det(V_n^\top V_n)}$, which is absorbed into the normalization of the posterior (see \cite{Federer1969}).
The notation \( \star \) is used for consistency with \cite{zhu2}, which will help in understanding how to handle the low-noise case discussed in Remark \ref{rem:low_noise}.  We note that the data $y_{1:T}$ has been omitted from $\pi_T^{\star}(dz_{1:T},d\theta)$ to reduce notational overload. However, the dependence on the data is evident, as \( x_n^{\star} \), which solves \( y_n = A_n x \), is explicitly included in \( u_n^{\star}(z) \).

The motivation of working with $z_{1:T}$ in \eqref{eq:post_cont} instead of $x_{1:T}$ should be clear: each $u_n^{\star}(z_n)$ lies on the manifold $\mathsf{M}_n=\{x\in\mathbb{R}^{d_x}: y_n-A_nx=0\}$ by construction.  As a result,  one focuses on sampling the randomness of dimension $d_x-d_y$ at the observation times, rather than on constructing a method that achieves sampling on the manifold.  This approach is,  of course,  a by-product of assuming a specific class of observation operators,  i.e.~of the type \eqref{eq:noise_obs}; extending it to more general cases may be possible, and requires further work. 

We note that, in principle,  given a probability measure on the collection of $d_y\times d_x$ matrices of full row rank,  one could also consider inference on all the $A_n$.  In such a situation,  however,  one must be mindful of providing an exact (and one-to-one) link between each $x_n^{\star}$ and $A_n$.  In the current setup, one can pre-compute these before using any computational algorithm, thereby providing a well-defined posterior density.  In the case where all $A_n$ are random, one needs to recompute each $x_n^{\star}$ in a unique manner.  As this seems problematic both computationally and mathematically, we leave the inference on $A_n$ for future work.

\subsection{Bridge Construction}
In practice, the transition density $f_{\theta,k-1,k}$ 
of \eqref{eq:diff} is often unavailable.  It is well-known that relying on naive time discretization and density approximation does not generally yield satisfactory results, especially when data are observed at \( \mathcal{O}(1) \) time frequency, as is the case here;  see, for instance, \cite{Durham01072002} and the later works \cite{beskos,jasra2025bayesianinferencenonsynchronouslyobserved}.  These articles show that using, for example, an Euler-Maruyama (EM) time discretization with the associated  time-discretized 
version of $f_{\theta,k-1,k}$ may require exponential effort (in some parameter of the algorithm which we do not define) in terms of the number of discretization points between observations. This challenge has been elegantly solved by using bridge constructions, as introduced in 
\cite{schauer2017guided,vd_meulen_guided_mcmc}, which have been adopted in many articles such as \cite{diff_bridge,beskos,jasra2025bayesianinferencenonsynchronouslyobserved,stanton}. 
Unlike the EM method mentioned earlier,
bridge constructions can avoid an exponential increase in
computational effort as the discretization becomes finer.
This is an important point, as we ultimately seek to use multilevel methods, which would not work if
one has an exponential effort as 
the discretization becomes finer.
We present the subsequent ideas for elliptic diffusions,  but using \cite{bierkens},  one can in principle consider
hypo-elliptic diffusion processes.

The following exposition draws on \cite{diff_bridge,beskos,jasra2025bayesianinferencenonsynchronouslyobserved,zhu2} and is included for completeness. Let $s_1,s_2\in\mathbb{N
}_0$ be two consecutive observation times, $x,x'\in\mathbb{R}^{d_x}$, and denote
$\mathbf{X}_{[s_1,s_2]}:=\{X_{t}\}_{t\in[s_1,s_2]}$, and $\mathbf{W}_{[s_1,s_2]}:=\{W_{t}\}_{t\in[s_1,s_2]}$. 
This diffusion bridge of \eqref{eq:diff}, starting from $x$ at time $s_1$ and reaching $x'$ at time $s_2$, has
drift coefficient given by $\mu_{\theta}(x)+\Sigma_{\theta}(x)\nabla\log{f}_{\theta,t,s_2}(x'|x)$, where the gradient is taken with respect to $x$
(as is the case throughout the section) and $\Sigma_{\theta}(x)=\sigma_{\theta}(x)\sigma_{\theta}(x)^{\top}$. Since the transition density $f_{\theta,t,s_{2}}(x'|x)$ from time $t$ to $s_2$ is unavailable, this drift term is intractable.
Let $\mathbb{P}_{\theta,x,x'}$ denote the law associated to  \eqref{eq:diff} on $[s_1,s_2]$, started at $x$ and conditioned to hit $x'$ at time $s_2$.

To approximate the diffusion bridge, one can introduce an auxiliary process $\{\tilde{X}_t\}_{t\in[s_1,s_2]}$ following:
\begin{align}
\label{eq:aux_SDE_tilde}
d \tilde X_{t} = \tilde \mu_{\theta}(t,\tilde X_{t})dt + \tilde \sigma_{\theta}(t,\tilde X_{t})dW_{t}, \quad t\in[s_1,s_2],\quad~\tilde{X}_{s_1} =x, 
\end{align}
where $\tilde \mu:[s_1,s_2]\times\mathbb{R}^{d_x}\times\mathbb{R}^{d_{\theta}}\rightarrow\mathbb{R}^{d_x}$ and $\tilde \sigma:[s_1,s_2]\times \mathbb{R}^{d_x}\times\mathbb{R}^{d_{\theta}}\rightarrow\mathbb{R}^{d_x\times d_x}$ are chosen such that 
\begin{equation}\label{eq:matching_condition}
\tilde \Sigma_{\theta}(s_2,x'):= \tilde \sigma_{\theta}(s_2,x') \tilde \sigma_{\theta}(s_2,x')^{\top} \equiv \Sigma_{\theta}(x'),
\end{equation}
and the transition density $\tilde{f}_{\theta,t,t'}(x'|x)$ is available in closed form for any $s_1\leq t<t'\leq s_2$ and $x,x'\in\mathbb{R}^{d_x}$; see \cite[Section 2.2]{schauer2017guided} for the technical details. 
The main purpose of $\{\tilde X_t\}_{t\in[s_1,s_2]}$ is to use the transition density $\tilde{f}_{\theta,t,s_2}(x'|\cdot)$ to construct another process $\mathbf{X^{\circ}}_{[s_1,s_2]}=\{X_t^\circ\}_{t\in[s_1,s_2]}$ conditioned to hit $x'$ at $t=s_2$. This constructed process will serve as an importance proposal for $\{X_t\}_{t\in[s_1,s_2]}$.  
More precisely, $\{X^{\circ}_t\}_{t\in[s_1,s_2]}$ follows
\begin{align}
\label{eq:aux_SDE}
d X^\circ_{t} = \mu_{\theta, s_2}^{\circ}(t,X^{\circ}_{t}; x')dt + \sigma_{\theta}(X^{\circ}_{t})dW_{t}, \quad t\in[s_1,s_2),\quad~X^{\circ}_{s_1} =x, 
\end{align}
where:
$$
\mu_{\theta,s_2}^{\circ}(t,x;x')=\mu_{\theta}(x)+\Sigma_{\theta}(x)\nabla \log\tilde{f}_{\theta, t,s_2}(x'|x),
$$ 
and we denote by 
 $\mathbb{P}^\circ_{\theta, x,x'}$ the probability law associated to (\ref{eq:aux_SDE}). 
The SDE \eqref{eq:aux_SDE} yields a mapping: 
\begin{equation}
(x,\mathbf{W}_{[s_1,s_2]},x')\rightarrow \mathbf{X^{\circ}}_{[s_1,s_2]}=C_{\theta,s_1,s_2}(x,\mathbf{W}_{[s_1,s_2]},x'),
\label{eq:map}
\end{equation} 
effectively reparametrizing the problem in terms of $(x,x')$ and the driving Wiener path $\mathbf{W}_{[s_1,s_2]}$.

When the diffusion process is elliptic (as we assume),  \cite{schauer2017guided} proves that $\mathbb{P}_{\theta,x,x'}$ and $\mathbb{P}^\circ_{\theta,x,x'}$ admit a Radon-Nikodym derivative: 
\begin{equation}
\frac{d\mathbb{P}_{\theta,x,x'} }{d \mathbb{P}^\circ_{\theta,x,x'} }(\mathbf{X}_{[s_1,s_2]})=
\exp\Big\{  \int_{s_1}^{s_2} L_{\theta,s_2}(t,X_t)dt\Big\} \times \frac{ \tilde{f}_{\theta,s_1,s_2}(x'|x)}{f_{\theta,s_1,s_2}(x'|x)},
\label{eq:density}
\end{equation}
where: 
\begin{align*}
L_{\theta,s_2}&(t,x):=\left(\mu_{\theta}(x)- \tilde{\mu}_{\theta}(t,x)\right)^{\top}\, \nabla\log\tilde{f}_{\theta,t,s_2}(x'|x)\\
&-\frac{1}{2}\textrm{Tr}\,\Big\{\,\big[ \Sigma_{\theta}(x)-\tilde{\Sigma}_{\theta}(t,x)\big] \big[ -\nabla^2\log\tilde{f}_{\theta,t,s_2}(x'|x)-\nabla\log\tilde{f}_{\theta,t,s_2}(x'|x)\nabla\log\tilde{f}_{\theta,t,s_2}(x'|x)^{\top} \big]\,\Big\} ,         
\end{align*}
with $\textrm{Tr}(A)$ denoting the trace of a square matrix $A\in\mathbb{R}^{d_x\times d_x}$.
In what follows we introduce the notation
$$
R_{\theta,s_1,s_2}(\mathbf{X}_{[s_1,s_2]}) := \frac{d\mathbb{P}_{\theta,x,x'} }{d \mathbb{P}^\circ_{\theta,x,x'} }(\mathbf{X}_{[s_1,s_2]})
f_{\theta,s_1,s_2}(x'|x).
$$

\subsection{Posterior of Interest}

Given the above bridge approach,  we can now specify an equivalent posterior to \eqref{eq:post_cont},  in that it admits
\eqref{eq:post_cont} as a marginal.  This probability measure,  following \cite{zhu2},  is
\begin{gather}
\pi_T^{\star,C}(dz_{1:T},d(\mathbf{w}_{[0,1]},\dots,\mathbf{w}_{[T-1,T]}),d\theta) \propto \notag \\
\prod_{k=1}^T\Big\{ 
R_{\theta, k-1,k}(C_{\theta,k-1,k}(u_{k-1}^{\star}(z_{k-1}),\mathbf{w}_{[k-1,k]},u_k^{\star}(z_k)))
\mathbb{W}(d\mathbf{w}_{[k-1,k]})
\lambda_{d_x-d_y}(dz_k)
\Big\}\nu(\theta) \lambda_{d_{\theta}}(d\theta),
\label{eq:bridge_post}
\end{gather}
where $\mathbb{W}$ is the law of a Brownian motion. The lowercase notation $\mathbf{w}_{[0,1]}, \ldots, \mathbf{w}_{[T-1,T]}$ denotes the realized values of the process, whereas their random variable counterparts are denoted by uppercase letters.

\subsection{Time Discretized Target}

The posterior distribution  \eqref{eq:bridge_post} is still intractable because the continuous process \(\mathbf{W}_{[k-1,k]}\) is not available, nor are the solution map \(C_{\theta,k-1,k}\) and the scaled Radon-Nikodym derivative \(R_{\theta,k-1,k}\).  To address this, we now introduce approximations that can be computed explicitly. For $k\in\{1,\dots,T\}$ and $\theta\in\mathbb{R}^{d_{\theta}}$, we focus on the interval $[k-1,k]$
and approximate the quantities mentioned above.  Let $\Delta_l=2^{-l}$,  $l\in\mathbb{N}_0$ denote the time discretization increment. 
We employ the standard Euler-Maruyama method:
\begin{equation}\label{eq:disc_circ}
\begin{aligned}
\bar{X}_{k-1}^{\circ,[l]} & = u_{k-1}^{\star}(z_{k-1}), \\
\bar{X}_{k-1+(j+1)\Delta_{l}}^{\circ,[l]} & = \bar{X}_{k-1+j\Delta_{l}}^{\circ,[l]} + 
\mu_{\theta,k}^{\circ}(k-1+j\Delta_{l},\bar{X}^{\circ,[l]}_{k-1+j\Delta_{l}}; u_k^{\star}(z_k))\Delta_{l}  
\\ & \quad +
\sigma_{\theta}(\bar{X}^{\circ,[l]}_{k-1+j\Delta_{l}})\left[W_{k-1+(j+1)\Delta_{l}}-W_{k-1+j\Delta_{l}}\right],\quad \text{for \(j \in \{0, 1, \ldots, \Delta_{l}^{-1}-2\}\)}, \\ 
\bar{X}_{k}^{\circ,[l]} & = u_{k}^{\star}(z_{k}).
\end{aligned}
\end{equation}
In the above equation, $\mathbf{W}_{[k-1,k]}^{[l]}=
(W_{k-1+\Delta_l}-W_{k-1},\dots,
W_{k-\Delta_l}-W_{k-2\Delta_l})\in\mathbb{R}^{d_l}$, for $d_l=d_x(\Delta_l^{-1}-1)$, is a vector of independent Brownian
increments, each with distribution
$\mathcal{N}(0,\Delta_l\mathtt{I}_{d_x})$. We denote the finite-dimensional Gaussian law of $\mathbf{W}_{[k-1,k]}^{[l]}$ 
by $\mathbb{W}^{[l]}$.
Thus, in \eqref{eq:disc_circ},  given $(u_{k-1}^{\star}(z_{k-1}),u_k^{\star}(z_k))$ and $\mathbf{W}_{[k-1,k]}^{[l]}$, the recursion \eqref{eq:disc_circ} induces a discretized path 
$\bar{X}_{k-1}^{\circ,[l]},\dots,\bar{X}_{k}^{\circ,[l]}$ with $\bar{X}_{k-1}^{\circ,[l]}=u_{k-1}^{\star}(z_{k-1})$ and $\bar{X}_{k}^{\circ,[l]}=u_{k}^{\star}(z_{k})$,  and we write such a path, including the starting and ending points, with the notation
$$
\{\bar{X}_{k-1+j\Delta_{l}}^{\circ,[l]}\}_{j=0}^{\Delta_l^{-1}}=\bar{C}_{\theta,k-1,k}^{[l]}(u_{k-1}^{\star}(z_{k-1}),\mathbf{W}_{[k-1,k]}^{[l]},u_k^{\star}(z_k)).
$$
We then set
\begin{equation}
\label{eq:noise_ml_R_l_ncou}
\begin{gathered}
\bar{R}_{\theta,k-1,k}^{[l]}\left(\{\bar{X}_{k-1+j\Delta_{l}}^{\circ,[l]}\}_{j=0}^{\Delta_l^{-1}}\right) = 
\exp\left\{
\Delta_l\sum_{j=0}^{\Delta_l^{-1}-1} L_{\theta,k}(k-1+j\Delta_l,\bar{X}_{k-1+j\Delta_l}^{\circ,[l]})
\right\}\tilde{f}_{\theta,k-1,k}(\bar{X}_{k}^{\circ,[l]}|\bar{X}_{k-1}^{\circ,[l]}),
\end{gathered}
\end{equation}
and define the following time-discretized posterior:
\begin{gather}
\pi_T^{\star,[l]}(dz_{1:T},d(\mathbf{w}_{[0,1]}^{[l]},\dots,\mathbf{w}_{[T-1,T]}^{[l]}),d\theta) \propto \notag \\
\prod_{k=1}^T\Big\{ 
\bar{R}_{\theta, k-1,k}^{[l]}(\bar{C}_{\theta,k-1,k}^{[l]}(u_{k-1}^{\star}(z_{k-1}),\mathbf{w}_{[k-1,k]}^{[l]},u_k^{\star}(z_k)))
\mathbb{W}^{[l]}(d\mathbf{w}_{[k-1,k]}^{[l]})
\lambda_{d_x-d_y}(dz_k)
\Big\}\nu(\theta) \lambda_{d_{\theta}}(d\theta),
\label{eq:bridge_post_time}
\end{gather}
which is an approximation of \eqref{eq:bridge_post}. Here, $\mathbf w_{[k-1,k]}^{[l]}\in\mathbb R^{d_l}$
is a realization of $\mathbf W_{[k-1,k]}^{[l]}$,
with $d_l=d_x(\Delta_l^{-1}-1)$.

\subsection{Multilevel Identity}

Let $\varphi:\mathbb{R}^{T(d_x-d_y)}\times\mathbb{R}^{d_{\theta}}\rightarrow\mathbb{R}$.  The well-known MLMC identity (see e.g.~\cite{Giles2008mlmc,giles1}) can be written as,  assuming all the expectations exist
\begin{equation}\label{eq:ml_id}
\pi_T^{\star,[L]}(\varphi) = \pi_T^{\star,[0]}(\varphi) + \sum_{l=1}^L \left\{
\pi_T^{\star,[l]}(\varphi) - \pi_T^{\star,[l-1]}(\varphi)
\right\},
\end{equation}
where for any $l\in\mathbb{N}_0$, $\pi_T^{\star,[l]}(\varphi) = \int 
\varphi(z_{1:T},\theta)
\pi_T^{\star,[l]}(dz_{1:T},d\theta)$,  with $\pi_T^{\star,[l]}(dz_{1:T},d\theta)$ the marginal of 
\eqref{eq:bridge_post_time}. 

Our objective is to approximate the R.H.S.~of \eqref{eq:ml_id}.  The term $\pi_T^{\star,[0]}(\varphi)$ can be approximated using any MCMC algorithm that can approximately sample from $\pi_T^{\star,[0]}$, and we will design such an algorithm in the following section.  The differences $\pi_T^{\star,[l]}(\varphi) - \pi_T^{\star,[l-1]}(\varphi)$ require a little more effort, and we will utilize  
the approach outlined in \cite{jasra_bpe_sde},  which we shall now discuss.

Consider $k\in\{1,...,T\}$ and $\theta\in\mathbb{R}^{d_\theta}$, we focus on the interval $[k-1,k]$ to build
a joint distribution over two trajectories 
$\bar{C}_{\theta,k-1,k}^{[l]}(u_{k-1}^{\star}(z_{k-1}),\mathbf{w}_{[k-1,k]}^{[l]},u_{k}^{\star}(z_{k}))$ and 
$\bar{C}_{\theta,k-1,k}^{[l-1]}(u_{k-1}^{\star}(z_{k-1}),\mathbf{w}_{[k-1,k]}^{[l-1]},u_{k}^{\star}(z_{k}))$.
For $l\geq 1$, we define the operator $\mathcal{S}^{[l]}:\mathbb{R}^{d_l}\rightarrow
\mathbb{R}^{d_{l-1}}$ such that, for all $k=1,...,T$,
\begin{equation}
\left(\mathcal{S}^{[l]}(\mathbf{w}_{[k-1,k]}^{[l]})\right)^{(j)}
=
\left(\mathbf{w}_{[k-1,k]}^{[l]}\right)^{(2j-1)}
+
\left(\mathbf{w}_{[k-1,k]}^{[l]}\right)^{(2j)}
,\quad j=1,\ldots,\Delta_{l-1}^{-1}-1,
\end{equation}
where the superscript $(j)$ indexes the $d_x$-dimensional Brownian increments.
Using the coupled Brownian increments
$\mathbf{w}_{[k-1,k]}^{[l]}$ and
$\mathcal{S}^{[l]}(\mathbf{w}_{[k-1,k]}^{[l]})$
to construct the fine-level and coarse-level trajectories,
respectively, yields their synchronous coupling;
see, e.g., \cite{jasra_bpe_sde} and the references therein.
We then consider the joint importance sampling probability measure
\begin{gather}
\tilde{\pi}_T^{\star,[l]}(dz_{1:T},d(\mathbf{w}_{[0,1]}^{[l]},\dots,\mathbf{w}_{[T-1,T]}^{[l]}),d\theta) \propto \notag \\
\prod_{k=1}^T\Big\{ 
\tilde{R}_{\theta, k-1,k}^{[l,l-1]}(u_{k-1}^{\star}(z_{k-1}),\mathbf{w}_{[k-1,k]}^{[l]},u_k^{\star}(z_k))
\mathbb{W}^{[l]}(d\mathbf{w}_{[k-1,k]}^{[l]})
\lambda_{d_x-d_y}(dz_k)
\Big\}\nu(\theta) \lambda_{d_{\theta}}(d\theta),
\label{eq:bridge_post_time_coup}
\end{gather}
where
\begin{equation}
\begin{split}
\tilde{R}_{\theta, k-1,k}^{[l,l-1]}(u_{k-1}^{\star}(z_{k-1}),\mathbf{w}_{[k-1,k]}^{[l]},u_k^{\star}(z_k))
= &
\frac{1}{2}\left\{
\bar{R}_{\theta, k-1,k}^{[l]}(\bar{C}_{\theta,k-1,k}^{[l]}(u_{k-1}^{\star}(z_{k-1}),\mathbf{w}_{[k-1,k]}^{[l]},u_k^{\star}(z_k))) \right. \\ & \left.
+ \bar{R}_{\theta, k-1,k}^{[l-1]}(\bar{C}_{\theta,k-1,k}^{[l-1]}(u_{k-1}^{\star}(z_{k-1}),\mathcal{S}^{[l]}(\mathbf{w}_{[k-1,k]}^{[l]}),u_k^{\star}(z_k)))
\right\}.
\end{split}
\end{equation}
Then, by setting
\begin{eqnarray*}
\tilde{R}_{\theta, k-1,k}^{f,[l]}(u_{k-1}^{\star}(z_{k-1}),\mathbf{w}_{[k-1,k]}^{[l]},u_k^{\star}(z_k)) & = &
\frac{\bar{R}_{\theta, k-1,k}^{[l]}(\bar{C}_{\theta,k-1,k}^{[l]}(u_{k-1}^{\star}(z_{k-1}),\mathbf{w}_{[k-1,k]}^{[l]},u_k^{\star}(z_k)))}{\tilde{R}_{\theta, k-1,k}^{[l,l-1]}(u_{k-1}^{\star}(z_{k-1}),\mathbf{w}_{[k-1,k]}^{[l]},u_k^{\star}(z_k))},\\
\tilde{R}_{\theta, k-1,k}^{c,[l-1]}(u_{k-1}^{\star}(z_{k-1}),\mathbf{w}_{[k-1,k]}^{[l]},u_k^{\star}(z_k)) & = &
\frac{\bar{R}_{\theta, k-1,k}^{[l-1]}(\bar{C}_{\theta,k-1,k}^{[l-1]}(u_{k-1}^{\star}(z_{k-1}),\mathcal{S}^{[l]}(\mathbf{w}_{[k-1,k]}^{[l]}),u_k^{\star}(z_k)))}{\tilde{R}_{\theta, k-1,k}^{[l,l-1]}(u_{k-1}^{\star}(z_{k-1}),\mathbf{w}_{[k-1,k]}^{[l]},u_k^{\star}(z_k))}, %
\end{eqnarray*}
we can write
\begin{eqnarray}
\pi_T^{\star,[l]}(\varphi) - \pi_T^{\star,[l-1]}(\varphi) & = &
\frac{\tilde{\pi}_T^{\star,[l]}\left(\varphi \prod_{k=1}^T\tilde{R}_{\theta, k-1,k}^{f,[l]}\right)}
{\tilde{\pi}_T^{\star,[l]}\left(\prod_{k=1}^T\tilde{R}_{\theta, k-1,k}^{f,[l]}\right)} 
-  %
\frac{\tilde{\pi}_T^{\star,[l]}\left(\varphi \prod_{k=1}^T\tilde{R}_{\theta, k-1,k}^{c,[l-1]}\right)}
{\tilde{\pi}_T^{\star,[l]}\left(\prod_{k=1}^T\tilde{R}_{\theta, k-1,k}^{c,[l-1]}\right)},
\label{eq:noise_ml_main_id}
\end{eqnarray}
where 
\begin{gather*}
\tilde{\pi}_T^{\star,[l]}\left(\varphi \prod_{k=1}^T\tilde{R}_{\theta, k-1,k}^{f,[l]}\right) = \notag \\ 
\int 
\varphi(z_{1:T},\theta)\left\{
\prod_{k=1}^T\tilde{R}_{\theta, k-1,k}^{f,[l]}(u_{k-1}^{\star}(z_{k-1}),\mathbf{w}_{[k-1,k]}^{[l]},u_k^{\star}(z_k))
\right\}
\tilde{\pi}_T^{\star,[l]}(dz_{1:T},d(\mathbf{w}_{[0,1]}^{[l]},\dots,\mathbf{w}_{[T-1,T]}^{[l]}),d\theta),
\end{gather*}
with a similar expression for $\tilde{\pi}_T^{\star,[l]}\left(\varphi \prod_{k=1}^T\tilde{R}_{\theta, k-1,k}^{c,[l-1]}\right)$ etc.

The idea underlying \eqref{eq:noise_ml_main_id} is similar to that of \cite{jasra_bpe_sde} and \cite{jasra2025bayesianinferencenonsynchronouslyobserved}, in that it seeks to exploit the strong convergence properties of the synchronous coupling of diffusions. However, constructing such a coupling while simultaneously sampling from the exact marginals $\pi_T^{\star,[l]}$ and $\pi_T^{\star,[l-1]}$ appears to be difficult. Instead, we introduce the artificial target $\tilde{\pi}_T^{\star,[l]}$. This target is constructed to retain the strong coupling properties between the two discretization levels. Since its marginals do not coincide with the desired targets $\pi_T^{\star,[l]}$ and $\pi_T^{\star,[l-1]}$, the resulting discrepancy is corrected through importance sampling.
To approximate the MLMC identity \eqref{eq:ml_id}, we therefore need to approximate expectations with respect to $\pi_T^{\star,[0]}$ and, independently for each level $l \in {1,\ldots,L}$, expectations with respect to $\tilde{\pi}_T^{\star,[l]}$. This is the focus of the next section.

\section{Computation and Theory}\label{sec:noise_ml_comp}

\subsection{MCMC for $\pi_T^{\star,[l]}$}\label{sec:mwpg}

We sample from the posterior distribution associated with a single discretization level \eqref{eq:bridge_post_time} by generalizing the Metropolis within Particle Gibbs (MwPG) sampler proposed in \cite{lindsten} (in the multilevel construction, this sampler is used at the coarsest level $l_0\in\mathbb{N}_0$). The algorithm utilizes the conditional backward particle filter (CBPF), which has improved mixing properties compared to the standard Conditional Particle Filter (CPF). The benefits of incorporating a backward simulator into the process have been well-documented. \cite{singh} establishes a tight upper bound on the mixing time of the CBPF at $\mathcal{O}(\log T)$. Under strong mixing assumptions, the CBPF achieves a computational time complexity of $\mathcal{O}(T\log T)$, significantly lower than the $\mathcal{O}(T^2)$ complexity of the CPF. The CPF requires a number of particles $N=\mathcal{O}(T)$ to remain efficient, which can be a computational burden, see \cite{andrieu, lindsten2015}. In contrast, various studies support the conclusion that the CBPF maintains its efficiency with a limited number of particles, regardless of $T$ \cite{lindsten2013, lindsten2014pgas, lee2020}, which is why we consider it in our work.

An idealized sampler targeting the discrete time posterior \eqref{eq:bridge_post_time} would alternate between the following two steps:
\begin{enumerate}
    \item\label{step:a} Draw $\theta^{\ast}|z_{1:T},\mathbf{w}_{[0,1]}^{[l]},\dots,\mathbf{w}_{[T-1,T]}^{[l]}\sim \pi_T^{\star,[l]}(d\theta|z_{1:T},\mathbf{w}_{[0,1]}^{[l]},\dots,\mathbf{w}_{[T-1,T]}^{[l]})$.
    \item\label{step:b} Draw $z_{1:T}^{\ast},\mathbf{w}_{[0,1]}^{[l],\ast},\dots,\mathbf{w}_{[T-1,T]}^{[l],\ast}|\theta^{\ast}\sim \pi_T^{\star,[l]}(dz_{1:T},d(\mathbf{w}_{[0,1]}^{[l]},\dots,\mathbf{w}_{[T-1,T]}^{[l]})|\theta^{\ast})$.
\end{enumerate}
The first step involves sampling from the conditional parameter density, which typically requires Metropolis-Hastings (MH) proposals. The second step consists of sampling from the smoothing distribution, which can be achieved using the CBPF (whose stationary distribution is  the exact smoothing distribution).  
In turn, the CBPF comprises two steps
\begin{enumerate}
    \item \label{step:a_cbpf} run a CPF, which propagates a particle system
    $\{z_{1:k}^m,\mathbf{w}_{[0,1]}^{[l],m},\mathbf{w}_{[1,2]}^{[l],m},\dots,\mathbf{w}_{[k-2,k-1]}^{[l],m},\mathbf{w}_{[k-1,k]}^{[l],m}\}_{m=1}^N$, with associated weights $\{w_{k}^{m}\}_{m=1}^N$, for $k=1,...,T-1$, until time $T$. This step is conditioned on a trajectory that survives all the resampling steps, with indices denoted as $j_{1:T}$. The pseudo-code for the CPF can be found in Appendix \ref{app:algorithms_single_level}, Algorithm \ref{alg:dtcpf}.
    \item \label{step:b_cbpf} run a backward simulator to sample a trajectory approximately distributed as the smoothing distribution. This step is detailed in Appendix \ref{app:algorithms_single_level}, Algorithm \ref{alg:bsi}. See also \cite[Section 3.2]{lindsten} for the derivation of the backward simulator.
\end{enumerate}
The derivation of the weights of the CPF is standard. At time instant $k=1,\dots,T$, let $\phi_k$ denote the proposal density for the randomness $z_k$. The particle weights are given by
\begin{equation} \label{eq:weights_pf_one_lv}
\begin{split}
    w_k^m & = \mathcal{A}_{k-1}^{\theta}\left((z_{k}^m,\mathbf{w}_{[k-1,k]}^{[l],m}),z_{k-1}^{i_k^m}\right) \\ & =\frac{\bar{R}^{[l]}_{\theta,k-1,k}(
\bar{C}^{[l]}_{\theta,k-1,k}(u_{k-1}^{\star}(z_{k-1}^{i_k^m}),\mathbf{w}_{[k-1,k]}^{[l],m},u_{k}^{\star}(z_k^m)))}{\phi_k(z_k^m)}, \quad \forall m=1,\dots,N,
\end{split}
\end{equation}
where, for $m=1,...,N$, $i_k^{m}$ is the index of an ancestor particle.
From these weights, we define the proposal kernel for the filter
\begin{equation}\label{eq:kernel_pf}
    M_k^{\theta}\left(i_k,\mathbf{w}_{[k-1,k]}^{[l]},z_{k}\right)
    =
    \frac{w_{k-1}^{i_k}}{\sum_{q=1}^N w_{k-1}^q}
    \,
    \phi_{k}(z_k )
    \,
    \Psi_{d_l}\left(
    \mathbf{w}_{[k-1,k]}^{[l]}; 0, \Delta_l \mathtt{I}_{d_l}
    \right).
\end{equation}
The notation $\Psi_{d}(\cdot;{\mu},\Sigma)$ refers to the $d$-dimensional Gaussian density with mean $\mu$ and covariance matrix $\Sigma$ and $\mathtt{I}_{d}$ is the $d$-dimensional identity matrix.

\begin{algorithm}[ptb]
  \caption{MwPG -- Metropolis within Particle Gibbs with Diffusion Bridges}
  \label{alg:mwpg}
  1. \textbf{Input:} $\theta(0)\sim\nu$, $z_{1:T}(0)$, with $z_i(0)\sim\phi_i$ for $i=1,\dots,T$, 
$\mathbf{w}_{[0,1]}^{[l]}(0), \mathbf{w}_{[1,2]}^{[l]}(0), \dots, \mathbf{w}_{[T-1,T]}^{[l]}(0)$, 
$j_{1:T}(0)$, $N_{\mathrm{MwPG}}>0$, proposal $q$, sequence $\{x_n^{\star}\}_{n=1}^T$
such that $A_n x_n^{\star}=y_n$, $n=1,\dots,T$, discretization level $l$.
  \noindent
 
  2. \textbf{For $r=1:N_{\mathrm{MwPG}}$, iterate:}
  \begin{enumerate}
  \item[(a)] MH step:
    \begin{itemize}
    \item Sample $\theta^{\prime\prime} \sim q(\cdot | \theta(r-1))$.
    \item Compute ${\alpha} = \alpha(\theta^{\prime\prime}, \theta(r-1), z_{1:T}(r-1),\mathbf{w}_{[0,1]}^{[l]}(r-1),\dots,\mathbf{w}_{[T-1,T]}^{[l]}(r-1))$ according to \eqref{eq:mwpg_aldef}.
    \item With probability ${\alpha}$, set $\theta(r) = \theta^{\prime\prime}$, otherwise set $\theta(r) = \theta(r-1)$.
    \end{itemize}
  \item[(b)] Use Algorithm \ref{alg:dtcpf} to run a PF targeting $\pi_T^{\star,[l]}(dz_{1:T},d(\mathbf{w}_{[0,1]}^{[l]},\dots,\mathbf{w}_{[T-1,T]}^{[l]})|\theta(r))$, conditioned on $\{z_{1:T}(r-1), \mathbf{w}_{[0,1]}^{[l]}(r-1),\dots,\mathbf{w}_{[T-1,T]}^{[l]}(r-1), j_{1:T}(r-1)\}$.
  \item[(c)] Use Algorithm \ref{alg:bsi} to run a backward simulator to generate $j_{1:T}(r)$. Set $z_{1:T}(r)$ to the corresponding particle trajectory and $\mathbf{w}_{[0,1]}^{[l]}(r),\dots,\mathbf{w}_{[T-1,T]}^{[l]}(r)$ to the corresponding noise variables.
  \end{enumerate}
 3. \textbf{Output:} $\left\{
z_{1:T}(r),
\mathbf{w}_{[0,1]}^{[l]}(r),\dots,\mathbf{w}_{[T-1,T]}^{[l]}(r),
\theta(r)
\right\}_{r=1}^{N_{\mathrm{MwPG}}}
$
\end{algorithm}

Algorithm \ref{alg:mwpg} is a variant of MwPG that utilizes diffusion bridges and the CBPF to sample from \eqref{eq:bridge_post_time}. 
Step (a) of Algorithm \ref{alg:mwpg} proposes a parameter $\theta^{\prime\prime}$ from $q(\cdot | {\theta}^\prime)$. Following \cite[Equation 2.5]{vd_meulen_guided_mcmc}, this parameter is accepted with a probability given by
\begin{equation} \label{eq:mwpg_aldef}
    \alpha({\theta}^{\prime\prime}, {\theta}^{\prime}, z_{1:T}^{\prime},\mathbf{w}_{[0,1]}^{[l],\prime},\dots,\mathbf{w}_{[T-1,T]}^{[l],\prime})=\min\left(1,\frac{ \pi_T^{\star,[l]}(\theta^{\prime\prime}|z_{1:T}^\prime,\mathbf{w}_{[0,1]}^{[l],\prime},\dots,\mathbf{w}_{[T-1,T]}^{[l],\prime})q({\theta}^{\prime}| {\theta}^{\prime\prime})}{\pi_T^{\star,[l]}(\theta^{\prime}|z_{1:T}^\prime,\mathbf{w}_{[0,1]}^{[l],\prime},\dots,\mathbf{w}_{[T-1,T]}^{[l],\prime})q({\theta}^{\prime\prime}| {\theta}^{\prime})}\right),
\end{equation}
where (in a slight abuse of notation)
\begin{equation}\label{eq:bridge_post_time_alpha}
\pi_T^{\star,[l]}(\theta|z_{1:T},\mathbf{w}_{[0,1]}^{[l]},\dots,\mathbf{w}_{[T-1,T]}^{[l]}) \propto
\prod_{k=1}^T\Big\{ 
\bar{R}_{\theta, k-1,k}^{[l]}(\bar{C}_{\theta,k-1,k}^{[l]}(u_{k-1}^{\star}(z_{k-1}),\mathbf{w}_{[k-1,k]}^{[l]},u_k^{\star}(z_k)))
\Big\}\nu(\theta). %
\end{equation}

\begin{rem}
    The acceptance ratio in \eqref{eq:mwpg_aldef} involves two Radon-Nikodym derivatives. Unlike many other applications, such as likelihood-based inference, we observe that the dominating measure $\mathbb{P}_{\theta,x,x'}^{\circ}$ depends on the parameters being inferred. The core of our approach is the reparametrization introduced in \eqref{eq:map}, which refers all the Radon-Nikodym derivatives appearing in \eqref{eq:mwpg_aldef} to a unique set of noise variables that is independent of the parameters.
\end{rem}

\begin{rem}
    To initialize Algorithm \ref{alg:mwpg}, we require a sequence $\{x_n^{\star}\}_{n=1}^{T}$ that satisfies the equation $y_n=A_nx_n^{\star}$, for $n=1,\dots,T$. Within the linear observation framework, $x_n^{\star}$ can be easily derived from $y_n$ using the pseudoinverse of $A_n$. 
    Specifically, given an arbitrary sequence $\{\hat{x}_n\}_{n=1}^T$, which can be generated by simulating the diffusion with a prior sample, one can choose the initial values as 
    \[
    x_n^{\star} = \hat{x}_n - A_n^T(A_nA_n^T)^{-1}(A_n\hat{x}_n-y_n), \quad\text{for $n=1,...,T$.}
    \]
    $x_n^{\star}$ will then satisfy $A_nx_n^{\star}=y_n$, for $n=1,...,T$. When $\hat{x}_n$ is obtained by
simulating the diffusion, the
initialization incorporates information from the
model dynamics and $x_n^{\star}$ preserves the component of $\hat{x}_n$ in the kernel of $A_n$.
\end{rem}

\subsection{MCMC for $\tilde{\pi}_T^{\star,[l]}$}\label{sec:amlmwpg}

In this section, we present the bi-level formulation of the MwPG algorithm, which allows for the drawing of samples from the coupled posterior distribution described in equation \eqref{eq:bridge_post_time_coup}. 

We begin by introducing the Multilevel-Conditional-Backward Particle Filter (MLCBPF). This method extends steps \ref{step:a_cbpf} and \ref{step:b_cbpf} of the CBPF by incorporating the coupled trajectories of the multilevel scheme. The coupled particle weights are defined as follows
\begin{equation} \label{eq:weights_pf_mlv}
\begin{split}
    \tilde{w}_k^m & = \tilde{\mathcal{A}}_{k-1}^{\theta}\left((z_{k}^m,\mathbf{w}_{[k-1,k]}^{[l],m}),z_{k-1}^{i_k^m}\right) =\frac{\tilde{R}^{[l,l-1]}_{\theta,k-1,k}(
u_{k-1}^{\star}(z_{k-1}^{i_k^m}),\mathbf{w}_{[k-1,k]}^{[l],m},u_{k}^{\star}(z_k^m))}{\phi_k(z_k^m)}, \quad \forall m=1,\dots,N,
\end{split}
\end{equation}
along with an associated particle kernel
\begin{equation}\label{eq:kernel_pf_mlv}
    \tilde{M}_k^{\theta}\left(i_k,\mathbf{w}_{[k-1,k]}^{[l]},z_{k}\right)
    =
    \frac{\tilde{w}_{k-1}^{i_k}}{\sum_{q=1}^N \tilde{w}_{k-1}^q}
    \,
    \phi_{k}(z_k )
    \,
    \Psi_{d_l}\left(
    \mathbf{w}_{[k-1,k]}^{[l]}; 0, \Delta_l \mathtt{I}_{d_l}
    \right).
\end{equation}
Pseudo-code for the MLCBPF is reported in Appendix \ref{app:algorithms_ml}, Algorithm \ref{mlalg:dtcbpfwithbridges}.
The multilevel extension of the MwPG algorithm is attained by substituting Steps (b) and (c) of Algorithm \ref{alg:mwpg} with their bi-level counterpart.  
This new algorithm is referred to as the Multilevel Metropolis within Particle Gibbs (MLMwPG), with its pseudo-code provided in Algorithm \ref{alg:amlmwpg}.
\begin{algorithm}[ptb]
  \caption{MLMwPG -- Multilevel Metropolis within Particle Gibbs }
  \label{alg:amlmwpg}
  1. \textbf{Input:} $\theta(0)\sim\nu$, $z_{1:T}(0)$, with $z_i(0)\sim\phi_i$ for $i=1,\dots,T$, 
$\mathbf{w}_{[0,1]}^{[l]}(0), \mathbf{w}_{[1,2]}^{[l]}(0), \dots, \mathbf{w}_{[T-1,T]}^{[l]}(0)$, 
$j_{1:T}(0)$, $N_{\mathrm{MLMwPG}}>0$, proposal $q$, sequence $\{x_n^{\star}\}_{n=1}^T$
such that $A_n x_n^{\star}=y_n$, $n=1,\dots,T$, discretization level $l$.
  \noindent

  2. \textbf{For $r=1:N_{\mathrm{MLMwPG}}$, iterate:}
  \begin{enumerate}
  \item[(a)] MH step:
    \begin{itemize}
    \item Sample $\theta^{\prime\prime} \sim q(\cdot | \theta(r-1))$.
    \item Compute $\tilde{\alpha} = \tilde{\alpha}(\theta^{\prime\prime}, \theta(r-1), z_{1:T}(r-1),\mathbf{w}_{[0,1]}^{[l]}(r-1),\dots,\mathbf{w}_{[T-1,T]}^{[l]}(r-1))$ according to \eqref{eq:mlmwpg_aldef}.
    \item With probability $\tilde{\alpha}$, set $\theta(r) = \theta^{\prime\prime}$, otherwise set $\theta(r) = \theta(r-1)$.
    \end{itemize}
  \item[(b)] Use Algorithm \ref{mlalg:dtcbpfwithbridges} to run a MLCBPF targeting $\tilde{\pi}_T^{\star,[l]}(dz_{1:T},d(\mathbf{w}_{[0,1]}^{[l]},\dots,\mathbf{w}_{[T-1,T]}^{[l]})|\theta(r))$, conditioned on $\{z_{1:T}(r-1), \mathbf{w}_{[0,1]}^{[l]}(r-1),\dots,\mathbf{w}_{[T-1,T]}^{[l]}(r-1), j_{1:T}(r-1)\}$. This yields $j_{1:T}(r)$. Set $z_{1:T}(r)$ to the corresponding particle trajectory and $\mathbf{w}_{[0,1]}^{[l]}(r),\dots,\mathbf{w}_{[T-1,T]}^{[l]}(r)$ to the corresponding noise variables.
  \end{enumerate}
 3. \textbf{Output:} $\left\{
z_{1:T}(r),
\mathbf{w}_{[0,1]}^{[l]}(r),\dots,\mathbf{w}_{[T-1,T]}^{[l]}(r),
\theta(r)
\right\}_{r=1}^{N_{\mathrm{MLMwPG}}}
$
\end{algorithm}
The acceptance probability associated with the MH step is given by
\begin{equation} \label{eq:mlmwpg_aldef}
    \tilde{\alpha}({\theta}^{\prime\prime}, {\theta}^{\prime}, z_{1:T}^{\prime},\mathbf{w}_{[0,1]}^{[l],\prime},\dots,\mathbf{w}_{[T-1,T]}^{[l],\prime})=\min\left(1,\frac{ \tilde{\pi}_T^{\star,[l]}(\theta^{\prime\prime}|z_{1:T}^\prime,\mathbf{w}_{[0,1]}^{[l],\prime},\dots,\mathbf{w}_{[T-1,T]}^{[l],\prime})q({\theta}^{\prime}| {\theta}^{\prime\prime})}{\tilde{\pi}_T^{\star,[l]}(\theta^{\prime}|z_{1:T}^\prime,\mathbf{w}_{[0,1]}^{[l],\prime},\dots,\mathbf{w}_{[T-1,T]}^{[l],\prime})q({\theta}^{\prime\prime}| {\theta}^{\prime})}\right),
\end{equation}
where 
\begin{equation}\label{eq:bridge_post_time_coup_alpha}
\tilde{\pi}_T^{\star,[l]}(\theta|z_{1:T},\mathbf{w}_{[0,1]}^{[l]},\dots,\mathbf{w}_{[T-1,T]}^{[l]}) \propto 
\prod_{k=1}^T\Big\{ 
\tilde{R}_{\theta, k-1,k}^{[l,l-1]}(u_{k-1}^{\star}(z_{k-1}),\mathbf{w}_{[k-1,k]}^{[l]},u_k^{\star}(z_k))
\Big\}\nu(\theta).%
\end{equation}

\subsection{Final MLMCMC Algorithm}\label{sec:final_mlmc}

Let $l_0\in\mathbb{N}_0$ and $L>l_0$. By relying on the framework presented in Section \ref{sec:mwpg} and \ref{sec:amlmwpg}, the multilevel estimator of \eqref{eq:ml_id} can be obtained by the following steps  
\begin{itemize}
    \item By using the MwPG (cf. Algorithm \ref{alg:mwpg}), draw $N_{l_0}$ samples from $\pi_T^{\star,[l_0]}$: 
        \begin{equation*}\label{eq:sample_from_bar_phi_n0}
        \left\{
        z_{1:T}(r),
        \mathbf{w}_{[0,1]}^{[l_0]}(r),\dots,\mathbf{w}_{[T-1,T]}^{[l_0]}(r),
        \theta(r)
        \right\}_{r=1}^{N_{l_0}},
            \end{equation*}
            and use them to compute 
            \begin{equation}\label{eq:el_0}
                \mathcal{E}_{l_0}^{N_{l_0}}(\varphi) = \frac{1}{N_{l_0}}\sum_{i=1}^{N_{l_0}}\varphi(z_{1:T}(i),\theta(i)).
            \end{equation}
    \item 
        For $l \in \{l_0+1, \dots, L\}$, run the MLMwPG (cf. Algorithm~\ref{alg:amlmwpg}) to obtain $N_l$ samples from 
        $\tilde{\pi}_T^{\star,[l]}$:
        \begin{equation*}\label{eq:sample_from_bar_phi_nl}
            \left\{
        z_{1:T}(r),
        \mathbf{w}_{[0,1]}^{[l]}(r),\dots,\mathbf{w}_{[T-1,T]}^{[l]}(r),
        \theta(r)
        \right\}_{r=1}^{N_{l}},
        \end{equation*}
        and use them to compute
         \begin{eqnarray}
        \mathcal{E}_{l}^{N_l}(\varphi)& = &
        \frac{\widehat{\tilde{\pi}}_T^{\star,[l],N_l}
        \left(\varphi \prod_{k=1}^T \tilde{R}_{\theta, k-1,k}^{f,[l]}\right)}
        {\widehat{\tilde{\pi}}_T^{\star,[l],N_l}
        \left(\prod_{k=1}^T \tilde{R}_{\theta, k-1,k}^{f,[l]}\right)}
        - 
        \frac{\widehat{\tilde{\pi}}_T^{\star,[l],N_l}
        \left(\varphi \prod_{k=1}^T \tilde{R}_{\theta, k-1,k}^{c,[l-1]}\right)}
        {\widehat{\tilde{\pi}}_T^{\star,[l],N_l}
        \left(\prod_{k=1}^T \tilde{R}_{\theta, k-1,k}^{c,[l-1]}\right)}
        ,\label{eq:el_mlmc}
        \end{eqnarray} 
        where
        \begin{gather*}
        \widehat{\tilde{\pi}}_T^{\star,[l],N_l}
        \left(\varphi \prod_{k=1}^T \tilde{R}_{\theta, k-1,k}^{f,[l]}\right) = \\ 
        \frac{1}{N_l}\sum_{i=1}^{N_l} \left[\varphi(z_{1:T}(i),\theta(i)) \prod_{k=1}^{T}\tilde{R}_{\theta(i), k-1,k}^{f,[l]}(u_{k-1}^{\star}(z_{k-1}(i)),\mathbf{w}_{[k-1,k]}^{[l]}(i),u_k^{\star}(z_k(i)))\right],
        \end{gather*}
        and $\widehat{\tilde{\pi}}_T^{\star,[l],N_l}
        \left(\varphi \prod_{k=1}^T \tilde{R}_{\theta, k-1,k}^{c,[l-1]}\right)$ is analogously defined.
        
    \item Compute the multilevel estimator 
        \begin{equation} \label{eq:a_multilevel_estimator}
            \mathcal{E}(\varphi)_{L}^{N_{l_0:L}}=\sum_{l=l_0}^{L} \mathcal{E}_l^{N_l}(\varphi).
        \end{equation}

\end{itemize}

\subsection{Theoretical Remarks}\label{sect:noise_ml_th_rmk}
The approach considered in this paper has been analyzed in different contexts in several works, including \cite{ml_cont,jasra_bpe_sde,ml_mv}.
These articles demonstrate that for a range of time-discretized processes, the error rates from the forward problem (when no data is available) are preserved, under certain assumptions, in the partially observed scenario. In this paper, we introduce an additional layer of complexity, similar to that presented in \cite{diff_bridge, jasra2025bayesianinferencenonsynchronouslyobserved}, by employing a bridging approach alongside the noiseless-observation case.
Nonetheless, following the work in \cite{diff_bridge,ml_cont,jasra_bpe_sde,ml_mv}, we expect that
\begin{equation}\label{eq:elA_second_moment_bound}
\mathbb{E}\Bigg[
    \Bigg(
    \mathcal{E}_{l}^{N_l}(\varphi)
    -
    \Big(
    \pi_T^{\star,[l]}(\varphi) - \pi_T^{\star,[l-1]}(\varphi)
    \Big)
    \Bigg)^2\Bigg]  %
  = \mathcal{O}\left(\frac{\Delta_l^{\beta}}{N_l}\right).
\end{equation}
In the context of our time discretization, the value of $\beta$ is that of the forward error rate, which has been proven to be $\beta=1$ and can be improved,  e.g.~by using the methods in \cite{iguchi}. In such cases, it is then well-known how to select $L$ and $N_l$ to achieve a $\mathcal{O}(\epsilon^2)$ MSE at a cost of $\mathcal{O}(\epsilon^{-2}\log(\epsilon)^2)$; see for example \cite{Giles2008mlmc}. The numerical examples presented below will indicate that this MSE-cost analysis applies to our problem, thereby supporting our conjecture.

\section{Numerical Results}\label{sec:noise_ml_numerics}

In this section, we conduct several numerical experiments to assess the performance of the multilevel estimator.  
In all experiments, we apply the Euler-Maruyama discretization scheme to the scaled and time-changed version of the guided proposal \eqref{eq:aux_SDE} introduced in \cite[Section~5]{vd_meulen_guided_mcmc}. The time-shift is designed so that, although the computations are performed on a uniform grid, the original process \eqref{eq:aux_SDE} will be evaluated on a finer discretization near the terminal time. This adjustment is made because the guiding term of the diffusion bridge becomes stronger as we approach the terminal time, as explained in \cite[section 5.2]{vd_meulen_guided_mcmc}. For completeness, we present the scaled and time-changed process in Appendix \ref{app:scale_shift}.

\subsection{Experimental Setup}

    The following numerical experiments compare the performance of the single-level Monte Carlo (MC) estimator with that of the MLMC estimator. 
     We consider the quantity of interest (QoI) $\varphi(z_{1:T},\theta)=\theta_i$, for $i=1,...,d_\theta$. We estimate the posterior mean of this quantity using either MC at level $l$, with an estimator analogous to \eqref{eq:el_0}, or MLMC, following the procedure outlined in Section \ref{sec:final_mlmc}.  

     To compare the computational performance of MC and MLMC under controlled error levels, we adopt an idealized calibration procedure in which a reference value for the QoI is used to estimate the bias and MSE of the estimators. 
     We consider a hierarchy of levels $l_0,...,L$, with $l_0\geq0,L>l_0$, and proceed as follows:
    \begin{enumerate}
    \item We use MC to estimate the quantity of interest at levels $l_0+1,...,L$.
    The number of samples \(N_l\) selected at each level is determined based on two criteria. First, the empirical squared bias of the Monte Carlo estimator must stabilize as \(N_l\) increases, indicating that it no longer decreases significantly with additional samples. Second, the variance of the estimator should be reduced to a level comparable to its squared bias.
         This choice guarantees that the mean squared error of the estimator is of the order of the squared bias. 
         We run multiple independent chains until the squared-bias and variance criteria are satisfied for all components of $\theta \in \mathbb{R}^{d_\theta}$. However, for each parameter \( \theta_i \), we allocate only the cost associated with the minimum number of samples required to meet both criteria for that parameter. 
    \item Next, for $l=l_0+1,\ldots,L$, we run MLMC from level $l_0$ to
level $l$ until the MSE of the multilevel estimator matches that of the
corresponding single-level estimator. For each level
$l=l_0+1,\ldots,L$, we set the number of samples per level as follows:
\begin{equation}\label{eq:nl_mlmc}
\begin{cases}
N_i
=
\left\lfloor
K(l)\Delta_i^{(\beta+\gamma)/2}
\right\rfloor,
&
i=l_0+1,\ldots,l,
\\[3mm]
N_{l_0}
=
\left\lfloor
K(l)\Delta_{l_0+1}^{(\beta+\gamma)/2}
\sqrt{
\frac{
\widehat{\mathrm{Var}}\left(
\mathcal{E}_{l_0}^{N_{\mathrm{pilot}}}(\varphi)
\right)
\left(
\Delta_{l_0+1}^{-\gamma}
+
\Delta_{l_0}^{-\gamma}
\right)
}{
\widehat{\mathrm{Var}}\left(
\mathcal{E}_{l_0+1}^{N_{\mathrm{pilot}}}(\varphi)
\right)
\Delta_{l_0}^{-\gamma}
}
}
\right\rfloor.
\end{cases}
\end{equation}
Here $\gamma=1$, while $\beta>0$ depends on the specific experiment. To select $N_{l_0}$, we utilize the two-level variance-cost allocation of \cite[Section~1.2]{giles1}; the variance ratio is estimated from independent pilot simulations, each using $N_{\mathrm{pilot}}$ samples, yielding the expression in \eqref{eq:nl_mlmc}.

The same scaling factor \( K(l) \) is applied at all levels, and it is increased until the MSE of the MLMC estimator matches the MSE of the corresponding MC estimator.
    \end{enumerate}
    For a simulation targeting level $l\in\{l_0,...,L\}$, the computational cost associated with the MLMC estimator is given by the formula 
        \begin{equation}\label{eq:cost_mlmc}
    \mathrm{Cost}_{\mathrm{MLMC},l_0,l}=N_{l_0}\Delta_{l_0}^{-1}+\sum_{k=l_0+1}^l N_k(\Delta_k^{-1}+\Delta_{k-1}^{-1}),
        \end{equation}
        while the cost for the single-level estimator is 
        \begin{equation}\label{eq:cost_mc}
        	\mathrm{Cost}_{\mathrm{MC},l}=N_l\Delta_l^{-1}.
        \end{equation}

    In these experiments, to reduce the number of burn-in iterations, we initialize the chain parameters using the computed reference value for the posterior mean. Since the choice of the burn-in length is not the focus of this manuscript, the computational costs of MC \eqref{eq:cost_mc} and MLMC \eqref{eq:cost_mlmc} exclude these iterations. We further set $N_{\mathrm{pilot}}$ equal to the burn-in length.

    Although the above procedure relies on a reference value for the posterior mean, the MLMC estimator can still be calibrated when no such reference is available.  In this scenario, the discretization bias can be estimated based on the multilevel corrections themselves. In practice, while the correction at the finest level indicates whether additional refinement is needed, the empirical variances and computational costs of the multilevel corrections can be used to determine the number of samples allocated to each level; see \cite[Section~3.1]{giles1}.

    In the numerical experiments below, we take the proposal density $\phi_k$ to be standard Gaussian for $k=1,...,T$.
    
    \subsubsection{Bi-dimensional Ornstein Uhlenbeck Process}  \label{sect:bou_example_mlmc}  

    We consider the following Bi-dimensional Ornstein Uhlenbeck (BOU) process
    \begin{equation} \label{eq:noise_ml_ model_bou_2}
    \begin{cases}
    dX_t = -\kappa X_tdt + \sigma d{W}_t,\quad t\in[0,T], \\
    X_0 = {x}_0, \\
    Y_n=X_{1,n}+X_{2,n},\quad n=1,2,...,T,
    \end{cases}
    \end{equation}
    where ${x}_0\in\mathbb{R}^2$, $\kappa>0$, $\sigma>0$, and $W_t$ is a two-dimensional Brownian motion. 
    The values ${x}_0=[0.47,0.45]$, $\kappa^{\star}=1$, and $\sigma^{\star}=0.5$ are used to generate a time series of $T=10$ observations. We employ $N = 3$ particles in the filter along with an observation matrix defined as $A_n = [1, 1]$ for $n = 1, \ldots, T$, whose kernel is spanned by the basis vector $V_n = [1; -1]$.
    For each $n=1,\ldots,T$, let $x,x'\in\mathbb{R}^2$ denote
    the initial and terminal points of the bridge on $[n-1,n]$.
    We choose the auxiliary process to be a scaled and shifted Brownian motion: \(\tilde{X}_t \sim \mathcal{N}_2( x , (t-n+1)\sigma^2\mathtt{I}_2)\), for $t\in[n-1,n]$.
    The corresponding guided bridge \eqref{eq:aux_SDE} between $x\in\mathbb{R}^2$ and $x'\in\mathbb{R}^2$ satisfies
    \begin{equation}
    \begin{cases}
    dX_t^\circ =
    \left(-\kappa X_t^\circ+\frac{x'-X_t^\circ}{n-t}\right)dt
    +\sigma dW_t,
    \quad t\in[n-1,n),\\
    X_{n-1}^\circ=x.
    \end{cases}
    \end{equation}
   The Metropolis step in Algorithms \ref{alg:mwpg} and \ref{alg:amlmwpg} updates the parameters using a Gaussian random-walk proposal applied to $(\kappa,\log(\sigma^2))$, with standard deviations $1.15$ and $0.45$, respectively. The prior distribution $\nu(\theta)$ is defined as $\log(\sigma^2)\sim\mathcal{N}(0,1)$ and $\kappa\sim\mathcal{N}(1,1)$, with the latter restricted to $\kappa>0$.

In this example, the quantities of interest are the posterior means of
$\kappa$ and $\sigma$, which can be accurately computed by numerical integration. Indeed,
$\widetilde{Y}_t=(X_{1,t}+X_{2,t})/\sqrt{2}$ and
$Z_t=(X_{1,t}-X_{2,t})/\sqrt{2}$ are independent one-dimensional OU processes that satisfy the following system of SDEs
\begin{equation}\label{eq:noise_ml_2_sde_y_t_bou}
\begin{cases}
d\widetilde{Y}_t=-\kappa \widetilde{Y}_t\,dt+\sigma\,dB_{1,t},\\
dZ_t=-\kappa Z_t\,dt+\sigma\,dB_{2,t},
\end{cases}
\end{equation}
where $B_t=[B_{1,t};B_{2,t}]$ is a two-dimensional standard Brownian motion. Hence, the exact transition probability density function can be factorized as the product of the independent transition densities along the observed and latent directions. We first assess the correctness of a discretization-free variant of
the MwPG Algorithm \ref{alg:mwpg}. For this purpose, we compute a high-fidelity
estimator of the QoI using a bridge-free variant of the algorithm, in which the exact transition density of the BOU model \eqref{eq:noise_ml_ model_bou_2} replaces the scaled Radon-Nikodym derivative \eqref{eq:noise_ml_R_l_ncou}.
This high-fidelity estimator will also provide a reference for the subsequent numerical investigation to assess the impact of time discretization on the accuracy of the MwPG and MLMwPG algorithms. 
The final reference is obtained by averaging the sample means across 600 runs of this bridge-free MwPG algorithm. Each run consists of 80000 iterations, with the first 5000 discarded as burn-in and the remaining 75000 used for estimation. The standard error of the reference solution is negligible compared to the numerical results displayed below. 
 As shown in Table~\ref{tab:noise_ml_2bou_reference_validation}, the numerical quadrature solution falls within the 95\% confidence interval of the reference estimator for both parameters. This indicates that, in a discretization-free scenario, the MwPG algorithm proposed in Section~\ref{sec:mwpg} accurately estimates the posterior means of the parameters.
\begin{table}[t]
    \centering
    \caption{Comparison between the high-fidelity MwPG reference estimator and the numerical quadrature solution.}
    \label{tab:noise_ml_2bou_reference_validation}
\begin{tabular}{c c c c}
    \hline
    Parameter & MwPG reference & 95\% CI & Quadrature \\
    \hline
    $\kappa$      & $1.7397$ & $[1.7385,\,1.7409]$ & $1.7406$ \\
    $\sigma$ & $0.8415$ & $[0.8412,\,0.8418]$ & $0.8414$ \\
    \hline
\end{tabular}
\end{table}

Next, we proceed to the Monte Carlo simulation:
    we start from $l_0=6$ and compute the MC estimator at levels $l=7,8,9$. The MSE is obtained by independently repeating each simulation 60 times. We use a burn-in length of 25000 iterations.

\begin{figure}[!htb]
      \centering
      \begin{minipage}{0.45\textwidth}
        \centering
        \includegraphics[width=\linewidth]{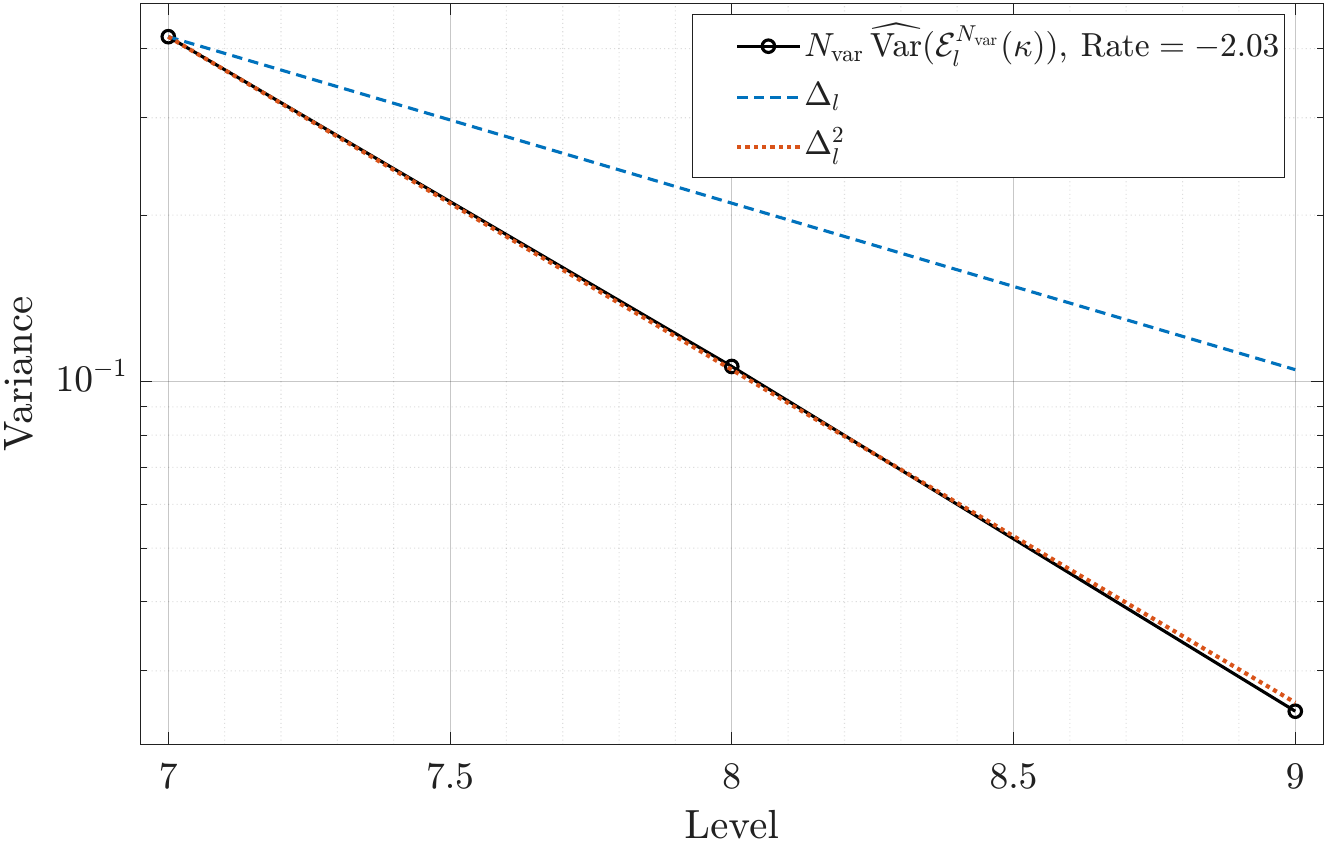}
      \end{minipage}\hfill
      \begin{minipage}{0.45\textwidth}
        \centering
        \includegraphics[width=\linewidth]{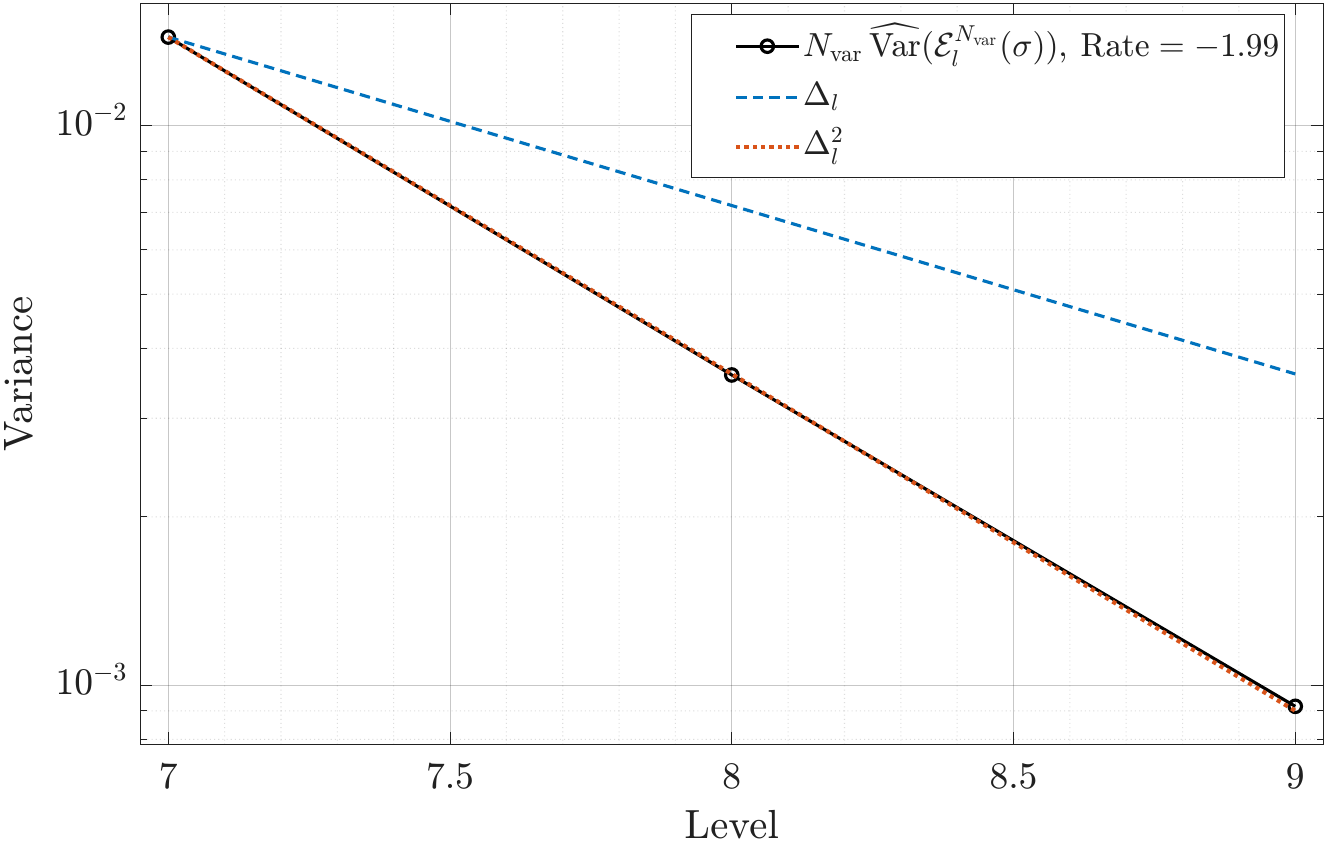}
      \end{minipage}
      \caption{
      Variance decay of the multilevel increments for the estimation of the parameters of the 2D OU model \eqref{eq:noise_ml_ model_bou_2}. The vertical axis is on a logarithmic scale.}
      \label{fig:noise_ml_variance_bou}
    \end{figure}

\begin{figure}[!htb]
      \centering
      \begin{minipage}{0.45\textwidth}
        \centering
        \includegraphics[width=\linewidth]{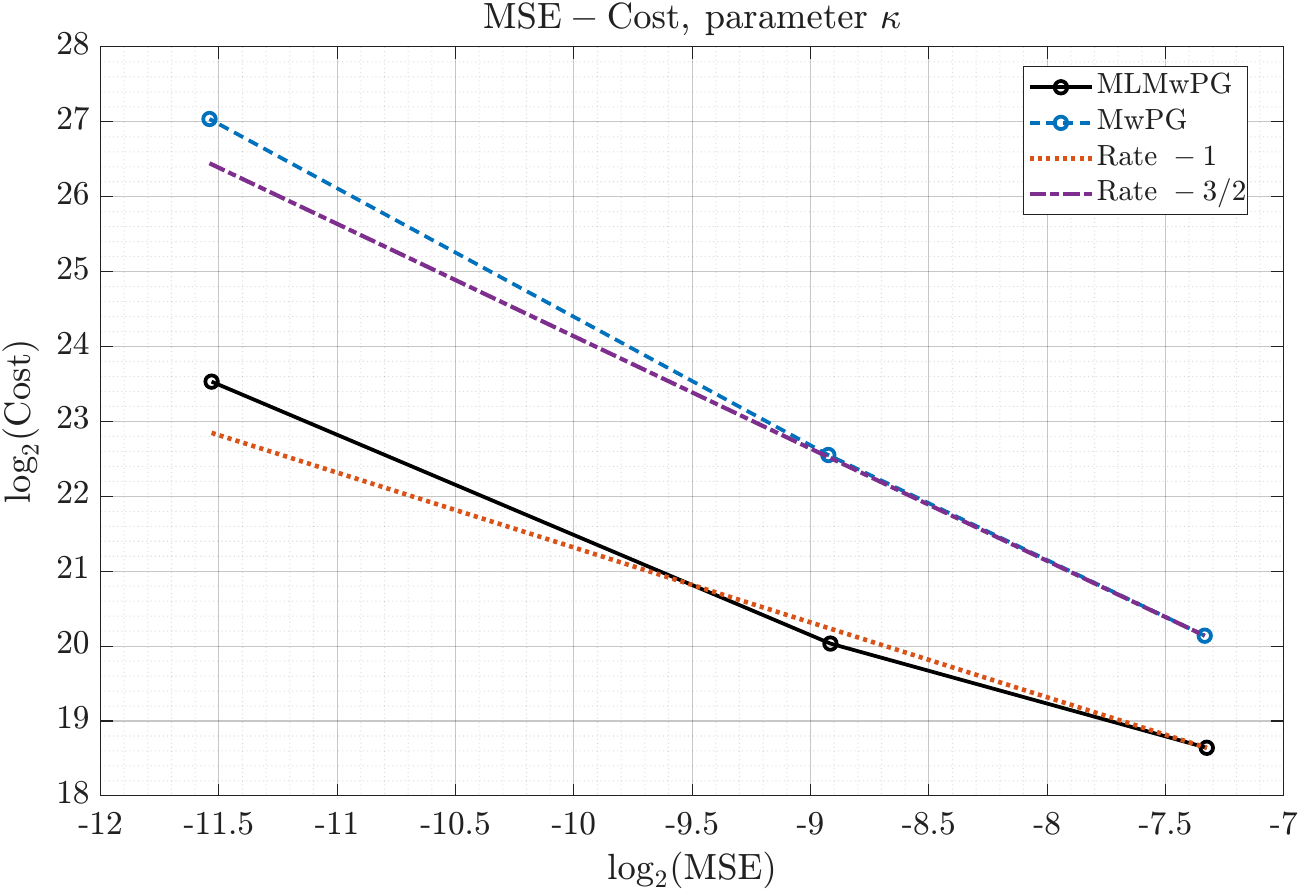}
      \end{minipage}\hfill
      \begin{minipage}{0.45\textwidth}
        \centering
        \includegraphics[width=\linewidth]{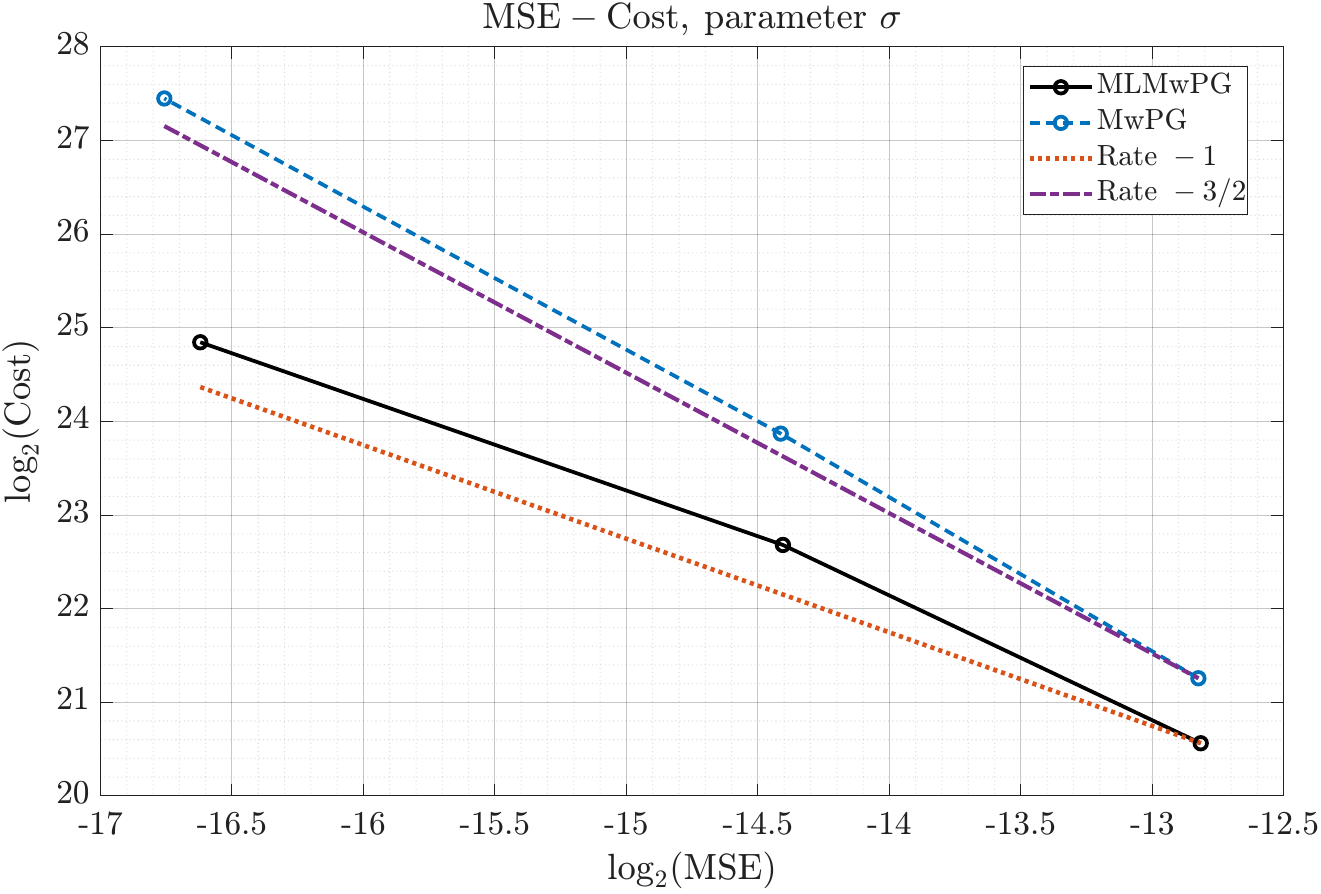}
      \end{minipage}
      \caption{MSE vs Cost for the 2D OU process \eqref{eq:noise_ml_ model_bou_2} }
      \label{fig:noise_ml_mse_bou}
    \end{figure}

We analyze the decay of \(N_l\mathrm{Var}(\mathcal{E}_l^{N_l}(\varphi))\), which, according to the theoretical considerations in Section \(\ref{sect:noise_ml_th_rmk}\) and the constant diffusion coefficient of the 2D OU model, is of the order \(\mathcal{O}(\Delta_l^{2})\). We estimate it using the 60 independent realizations of $\mathcal{E}_l^{N_l}(\varphi)$, maintaining a common sample size of $N_l=N_{\mathrm{var}}=15000$ after the burn-in period at all correction levels. In Figure \(\ref{fig:noise_ml_variance_bou}\), we plot the rescaled variance, which aligns well with the predicted rate of \(\Delta_l^2\).
Specifically, based on these results, in \eqref{eq:nl_mlmc}, we set $\beta=2.03$ to estimate the QoI $\varphi(z_{1:T},\theta)= \kappa$ and $\beta=1.99$ for $\varphi(z_{1:T},\theta)=\sigma$.
 We now move to the MSE analysis. In Figure \ref{fig:noise_ml_mse_bou}, we compare the MSE achieved with the single-level MwPG and its multilevel version, MLMwPG. The estimated convergence rates of $\log_2(\text{Cost})$ with respect to $\log_2(\text{MSE})$ are reported in Table \(\ref{tab:noise_ml_mse_rates_bou}\). 

Overall, we observe that the performance of the MLMC estimator is superior to that of the standard MC estimator at an equivalent MSE. The discrepancy between the two estimates increases as we approach the asymptotic regime by refining the time-step discretization. 

\begin{table}[t]
  \centering
  \begin{tabular}{lllc}
    \toprule
    Model & Method & Parameter & Rate \\
    \midrule
    \multirow{4}{*}{2D-OU}
      & MLMwPG & $\kappa$       & $-1.19$ \\
      & MLMwPG & $\sigma$  & $-1.11$ \\
      & MwPG    & $\kappa$       & $-1.65$ \\
      & MwPG    & $\sigma$  & $-1.57$ \\
    \bottomrule
  \end{tabular}
  \caption{Estimated rate of decay of the logarithm of the computational cost w.r.t. the logarithm of MSE for the 2D OU process \eqref{eq:noise_ml_ model_bou_2}. The simulations target the levels $L=7,\:8,\:9$. The rates are fitted to Figure \ref{fig:noise_ml_mse_bou}. }
  \label{tab:noise_ml_mse_rates_bou}
\end{table}

    \subsubsection{Nonconstant Diffusion Coefficient Model} \label{sect:ncou_example_mlmc}

As a second experiment, we consider a two-dimensional SDE with a nonconstant diffusion coefficient,
\begin{equation}\label{eq:noise_ml_model_ncou}
\begin{cases}
dX_t=b_{\sigma,\kappa}(X_t)\,dt+G_\sigma(X_t)\,dW_t,
\quad t\in[0,T],\\
X_0=x_0,\\
Y_n=X_{1,n}+X_{2,n},\quad n=1,\ldots,T,
\end{cases}
\end{equation}
where
\[
b_{\sigma,\kappa}(x)
=
\begin{bmatrix}
-\kappa x_1\\[1mm]
-\kappa\left(x_2-\frac12\tanh(x_1)\right)
-\frac{\kappa}{2}x_1\operatorname{sech}^2(x_1)
-\frac{\sigma^2}{2}\operatorname{sech}^2(x_1)\tanh(x_1)
\end{bmatrix},
\]
and
\[
G_\sigma(x)
=
\sigma
\begin{bmatrix}
1 & 0\\[1mm]
\frac12\operatorname{sech}^2(x_1) & 1
\end{bmatrix}.
\]
The parameters of interest are $(\sigma,\kappa)$. We consider $T=10$ observations, generated with $x_0=[1;1]$, $\kappa=1$, and $\sigma=0.5$, and employ $N=10$ particles in the filter. As in the previous example, the observation matrix is $A_n=[1,1]$, whose kernel is spanned by $V_n=[1;-1]$, for $n=1,\ldots,T$.

The model is derived from the following nonlinear transformation:
\begin{equation}\label{eq:noise_ml_transform_BOU}
X_t=F(S_t),
\qquad
F(s_1,s_2)
=
\begin{pmatrix}
s_1\\
s_2+\frac12\tanh(s_1)
\end{pmatrix},
\end{equation}
where $S_t$ is the two-dimensional BOU process introduced in the previous experiment \eqref{eq:noise_ml_ model_bou_2}. 
For simulating the bridge \eqref{eq:aux_SDE} with initial point $x\in\mathbb{R}^2$ and terminal point $x'\in\mathbb{R}^2$, we use as auxiliary process a scaled and shifted Brownian motion: \(\tilde{X}_t \sim \mathcal{N}_2( x , (t-n+1)G_\sigma(x')G_\sigma(x')^T)\), for $t\in[n-1,n]$.
The corresponding guided process is
\begin{equation}
\begin{cases}
dX_t^\circ =
\left(
b_{\sigma,\kappa}(X_t^\circ)
+\Sigma_\sigma(X_t^\circ)\Sigma_\sigma(x')^{-1}
\dfrac{x'-X_t^\circ}{n-t}
\right)dt
+G_\sigma(X_t^\circ)dW_t,
\quad t\in[n-1,n),\\
X_{n-1}^\circ=x,
\end{cases}
\end{equation}
where $\Sigma_\sigma(u)=G_\sigma(u)G_\sigma(u)^T$.
The Metropolis step is set up as in the previous numerical experiment, with standard deviations of $0.59$ and $0.92$ for $\log(\sigma^2)$ and $\kappa$, respectively.

This representation is used only to construct an accurate reference value for the posterior mean of the QoI. In particular, since the transition density of the BOU process is analytically known and the transformation is invertible with a unit Jacobian, we can evaluate the transition density of \(X_t\). Hence, we can accurately approximate the corresponding posterior expectations through numerical integration.  

\begin{figure}[!htb]
      \centering
      \begin{minipage}{0.45\textwidth}
        \centering
        \includegraphics[width=\linewidth]{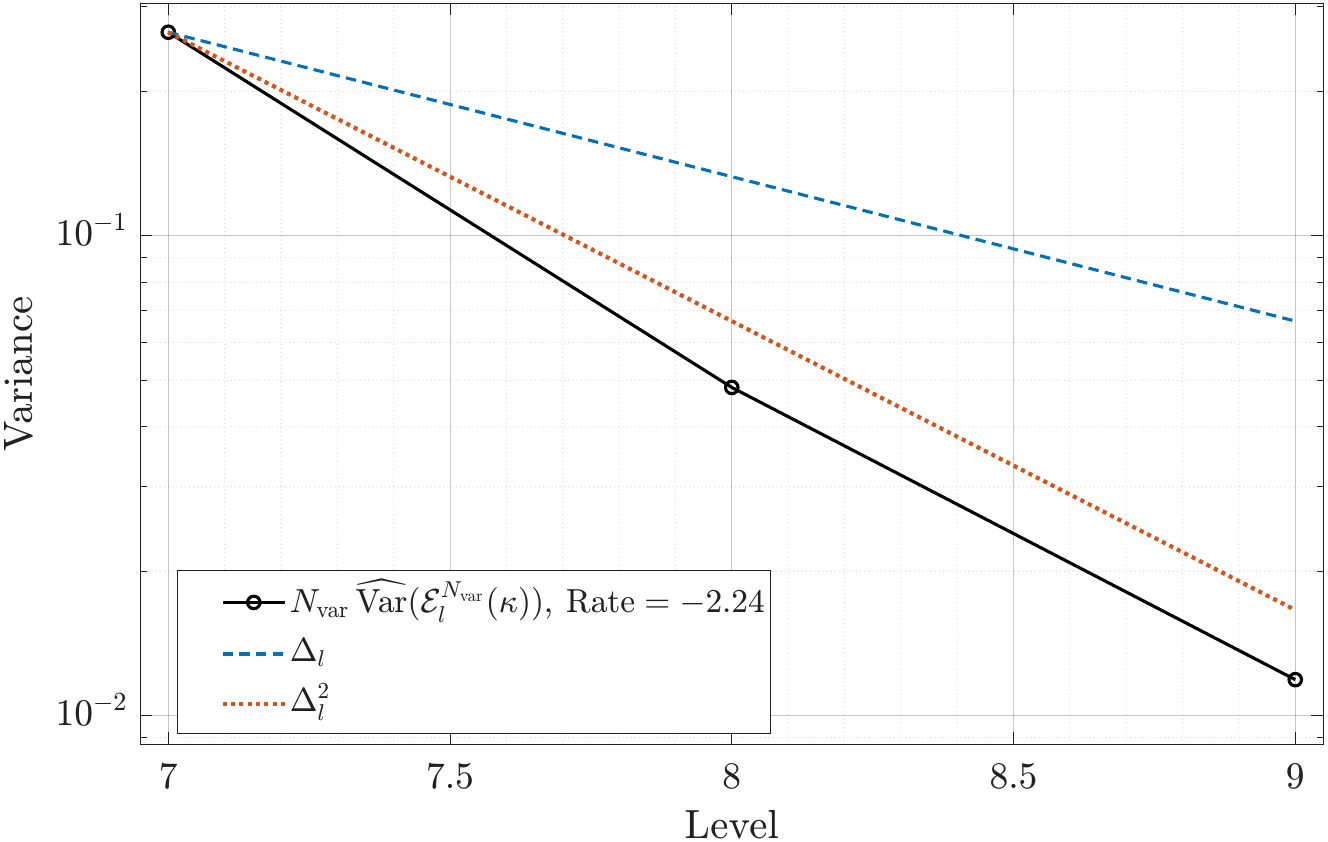}
      \end{minipage}\hfill
      \begin{minipage}{0.45\textwidth}
        \centering
        \includegraphics[width=\linewidth]{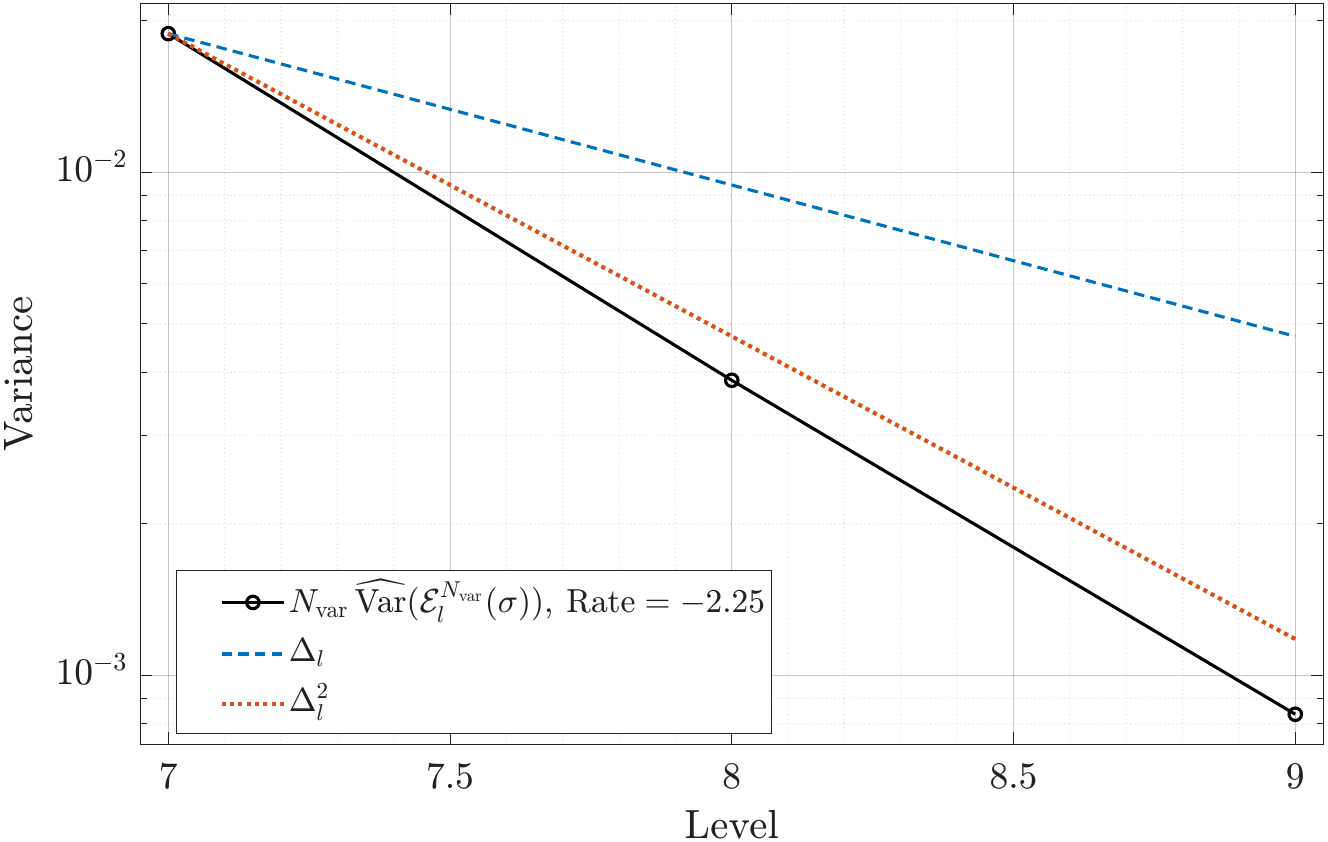}
      \end{minipage}
      \caption{
      Variance decay of the multilevel increments for the estimation of the parameters of the 2D model \eqref{eq:noise_ml_model_ncou}. The vertical axis is on a logarithmic scale.}
      \label{fig:noise_ml_variance_ncbou}
    \end{figure}

For the numerical experiments, we start from $l_0=6$ and compute the MC estimator at levels $l=7,8,9$. We obtain the MSE by independently repeating each simulation $72$ times and use a burn-in length of 35000 iterations.
We then analyze the decay of $N_{\mathrm{var}}\mathrm{Var}(\mathcal{E}_l^{N_{\mathrm{var}}}(\varphi))$, estimated from the sample variance of the 72 independent realizations of $\mathcal{E}_l^{N_{\mathrm{var}}}(\varphi)$, using $N_{\mathrm{var}} = 20000$ post-burn-in samples at all correction levels. Figure~\ref{fig:noise_ml_variance_ncbou} shows the results. While theory suggests that $\beta = 1$, our observations indicate that $\beta > 1$. Precisely, we use \( \beta = 2.24 \) for estimating \( \kappa \) and \( \beta = 2.25 \) for estimating \( \sigma \).
The faster decay may be linked to the use of the time-changed and scaled process \eqref{scaled_shifted_proc} for the bridge discretization. Similar convergence behavior, in settings with a nonconstant diffusion coefficient, is also reported in \cite{vd_meulen_guided_mcmc}. A more thorough investigation of the mechanism underlying this improved rate is left to future work.

\begin{figure}[!htb]
      \centering
      \begin{minipage}{0.45\textwidth}
        \centering
        \includegraphics[width=\linewidth]{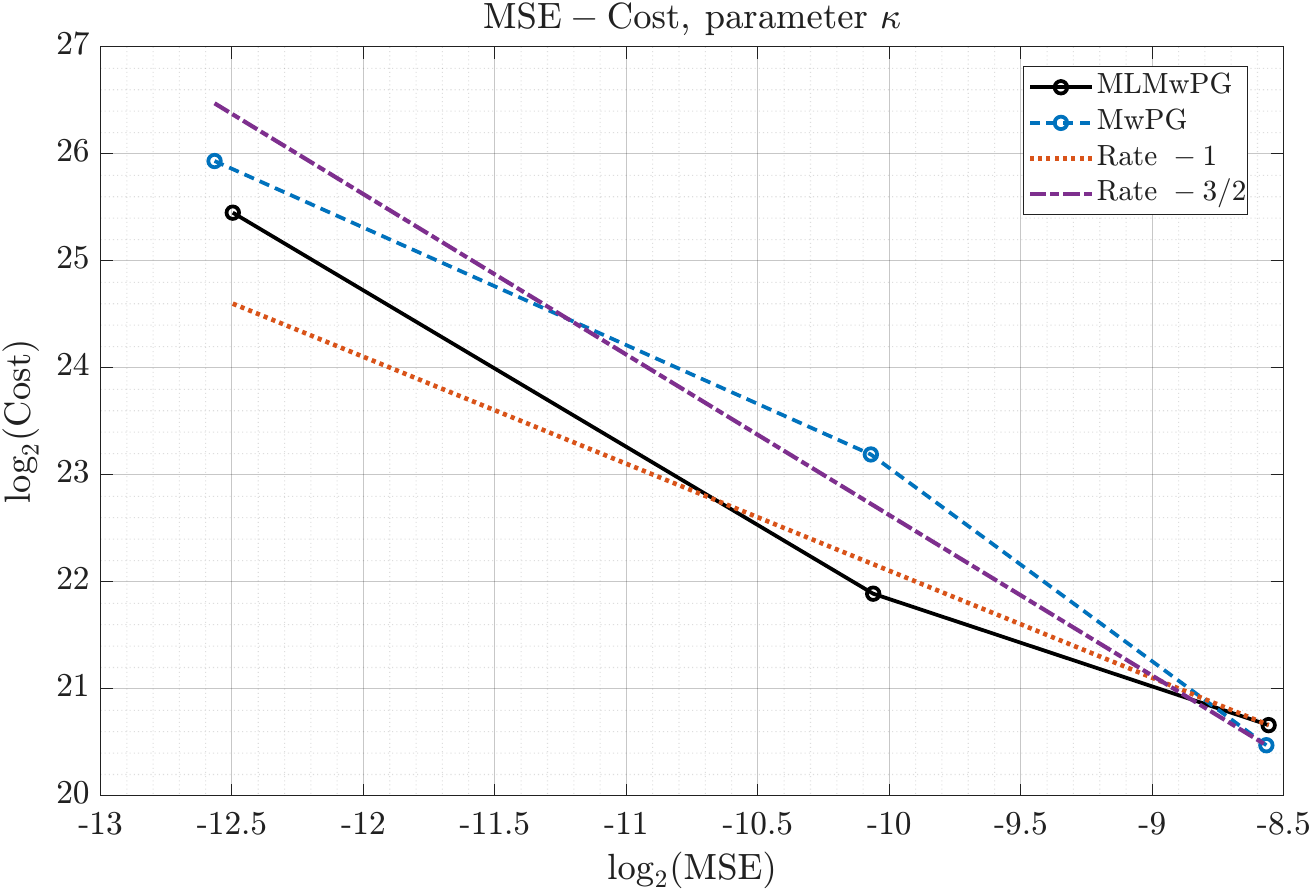}
      \end{minipage}\hfill
      \begin{minipage}{0.45\textwidth}
        \centering
        \includegraphics[width=\linewidth]{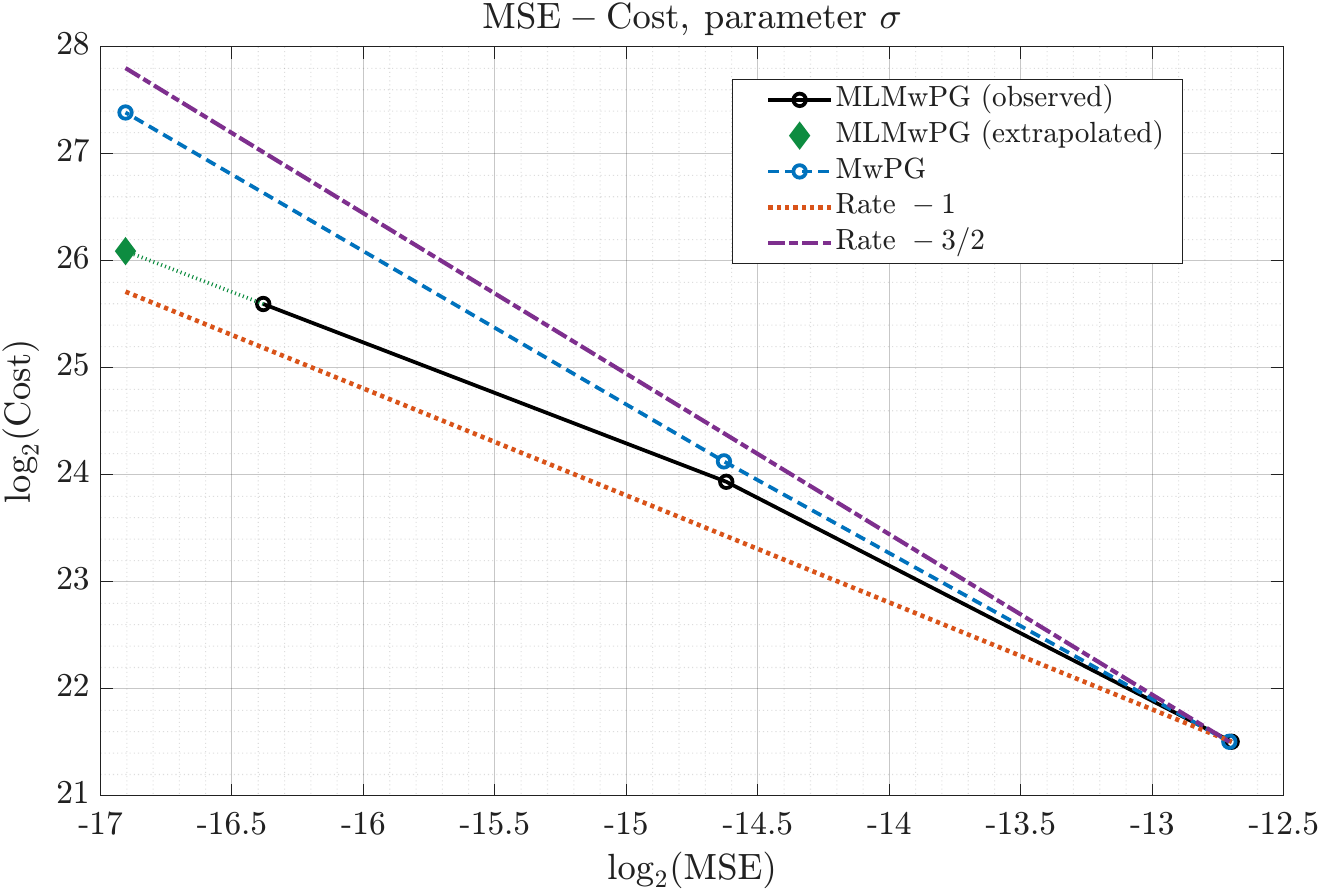}
      \end{minipage}
      \caption{MSE vs Cost for the 2D process \eqref{eq:noise_ml_model_ncou} }
      \label{fig:noise_ml_mse_ncbou}
    \end{figure}

Finally, we compare the computational cost of the single-level MwPG estimator and its multilevel counterpart, MLMwPG, at equivalent MSE. The results are reported in Figure \ref{fig:noise_ml_mse_ncbou}, and the convergence rates are reported in Table \ref{tab:noise_ml_mse_rates_ncbou}. 
Due to the high computational cost of reaching bias stabilization for the MwPG estimator of $\sigma$, the final point of the multilevel simulation was linearly extrapolated on the log-MSE versus log-cost graph to reach the target MSE. This extrapolated point was also included in the
convergence-rate fit.
Slight deviations from the theoretical convergence rates can be attributed to the challenges in balancing the variance and bias of the MC estimator. Our results indicate that MLMwPG improves computational efficiency in estimating the diffusion coefficient while remaining competitive in inferring the drift parameter.
\begin{table}[t]
  \centering
  \begin{tabular}{lllc}
    \toprule
    Model & Method & Parameter & Rate \\
    \midrule
    \multirow{4}{*}{2D nonconstant diffusion}
      & MLMwPG & $\kappa$       & $-1.26$ \\
      & MLMwPG & $\sigma$  & $-1.09$ \\
      & MwPG    & $\kappa$       & $-1.36$ \\
      & MwPG    & $\sigma$  & $-1.40$ \\
    \bottomrule
  \end{tabular}
    \caption{Estimated rate of decay of the logarithm of the computational cost w.r.t. the logarithm of MSE for the diffusion model with nonconstant diffusion \eqref{eq:noise_ml_model_ncou}. The simulations target the levels $L=7,\:8,\:9$. The rates are fitted to Figure \ref{fig:noise_ml_mse_ncbou}. }
  \label{tab:noise_ml_mse_rates_ncbou}
\end{table}

\section{Conclusions}

In this work, we proposed a multilevel approach to Bayesian inference for a class of partially observed diffusion processes in the zero-observation-noise regime, which also applies to the low-noise scenario. 
Our study is supported by numerical tests indicating that our estimator is effective for elliptic SDEs. 

One limitation of our method is that the initial level of the MLMC estimator must be carefully selected to ensure stable generation of diffusion bridges. This requirement forces us to start at a relatively fine level \( l_0 \), which already has low bias, thereby reducing the computational advantages of utilizing higher levels in the MLMC telescopic expansion.

In principle, our approach could be extended to hypoelliptic SDEs and incorporate higher-order numerical discretization techniques, alongside an antithetic multilevel estimator of posterior expectations; see \cite{bierkens,iguchi}. Furthermore, the proposed algorithms can be adapted to low-noise regimes, as discussed in Remark \ref{rem:low_noise}.
Future research could also focus on extending our methodology to nonlinear observation operators; we envisage tackling this challenge by exploiting the geometry of the observation manifold.

\begin{appendices}
\addappheadtotoc

\clearpage
\section{Additional Numerical Algorithms for sampling from $\pi_T^{\star,[l]}$}\label{app:algorithms_single_level}
\begin{algorithm}[!htbp]
\caption{Conditional Auxiliary Particle Filter with Diffusion Bridges}
\label{alg:dtcpf}
\begin{enumerate}
\item \textbf{Input:} 

$l\in\mathbb{N}_0$,  
$(z_1^{\prime},\dots,z_T^{\prime})$, $(\mathbf{w}_{[0,1]}^{[l],\prime},\dots,\mathbf{w}_{[T-1,T]}^{[l],\prime})$, $j_1,\dots,j_T$, $\theta\in\mathbb{R}^{d_\theta}$, $x_0\in\mathbb{R}^{d_x}$, number of particles $N\in\mathbb{N}$, $z_0^m=0$, for $m=1,\ldots,N$, proposal density $\phi_{k}$, for $k=1,\ldots,T$, and initial particles' weights $w_{0}^m = 1/N$, for $m=1,...,N$,

\item \textbf{For $k=1,...,T$:} 
\begin{itemize}
    \item Independently sample, according to \eqref{eq:kernel_pf}, $(i_k^m,\mathbf{w}_{[k-1,k]}^{[l],m},z_k^m) \sim M_k^{\theta}(i_k,\mathbf{w}_{[k-1,k]}^{[l]},z_k)$ for $m=1,...,N$, $m\neq j_k$. 
    \item For $m=j_k$ set $z_k^{j_k} = z_k^{\prime}$, $\mathbf{w}_{[k-1,k]}^{[l],j_k} = \mathbf{w}_{[k-1,k]}^{[l],\prime}$.
    \item Sample $i_k^{j_k}$ according to 
    \begin{equation*}
        \mathbb{P}(i_k^{j_k}=m)= \frac{w_{k-1}^{m}\bar{R}^{[l]}_{\theta,k-1,k}(
\bar{C}^{[l]}_{\theta,k-1,k}(u_{k-1}^{\star}(z_{k-1}^m),\mathbf{w}_{[k-1,k]}^{[l],{j_k}},u_{k}^{\star}(z_{k}^{j_k})))}{\sum_{q=1}^{N} w_{k-1}^{q}\bar{R}^{[l]}_{\theta,k-1,k}(
\bar{C}^{[l]}_{\theta,k-1,k}(u_{k-1}^{\star}(z_{k-1}^{q}),\mathbf{w}_{[k-1,k]}^{[l],{j_k}},u_{k}^{\star}(z_{k}^{j_k})))}.
    \end{equation*}
    \item Use \eqref{eq:weights_pf_one_lv} to compute $w_{k}^m=\mathcal{A}_{k-1}^{\theta}\left((z_{k}^m,\mathbf{w}_{[k-1,k]}^{[l],m}),z_{k-1}^{i_k^m}\right)$,  for $m=1,...,N$.
\end{itemize}
\item \textbf{Output:} $\{z_{1:T}^m,\mathbf{w}_{[0,1]}^{[l],m},\dots,\mathbf{w}_{[T-1,T]}^{[l],m},w_{1:T}^{m}\}_{m=1}^N$ 
\end{enumerate}
\end{algorithm}
\begin{algorithm}[!htbp]
  \caption{Backward simulator}
  \label{alg:bsi}
    \begin{enumerate}
  \item \textbf{Input:} 

  $\{z_{1:T}^m,\mathbf{w}_{[0,1]}^{[l],m},\dots,\mathbf{w}_{[T-1,T]}^{[l],m},w_{1:T}^{m}\}_{m=1}^N$: weighted particle system obtained by running a PF.

 \item \textbf{Initialise:} Sample $j_T$ with probability $\mathbb{P}(j_T=m)=w_{T}^{m} / \sum_{q=1}^N w_{T}^{q} $, for $m=1,\ldots,N$.

\item \textbf{For $k =T-1:-1:1$:} 
  \begin{enumerate}
  \item[(a)]\label{step:a_back} Given $(\mathbf{w}_{[k,k+1]}^{[l],j_{k+1}},z_{k+1}^{j_{k+1}})$, compute the smoothing weights,
    \begin{align*}
      w_{k|T}^m = \frac{w_{k}^m\bar{R}^{[l]}_{\theta,k,k+1}(
\bar{C}^{[l]}_{\theta,k,k+1}(u_{k}^{\star}(z_{k}^{m}),\mathbf{w}_{[k,k+1]}^{[l],j_{k+1}},u_{k+1}^{\star}(z_{k+1}^{j_{k+1}})))}{\sum_{q=1}^N w_{k}^q\bar{R}^{[l]}_{\theta,k,k+1}(
\bar{C}^{[l]}_{\theta,k,k+1}(u_{k}^{\star}(z_{k}^{q}),\mathbf{w}_{[k,k+1]}^{[l],j_{k+1}},u_{k+1}^{\star}(z_{k+1}^{j_{k+1}})))}, \quad \text{for $m = 1,...,N$.}
    \end{align*}
  \item[(b)] Set $j_k = m$ with probability $w_{k|T}^m$, for $m=1,\ldots,N$.
    \end{enumerate}
    
\item \textbf{Output:} $(z_1^{j_1},\dots,z_T^{j_T})$, $(\mathbf{w}_{[0,1]}^{[l],j_1},\dots,\mathbf{w}_{[T-1,T]}^{[l],j_T})$, $j_{1:T}$.
\end{enumerate}
 
\end{algorithm}

\FloatBarrier
\clearpage

\section{Additional Numerical Algorithms for Sampling from $\tilde{\pi}_T^{\star,[l]}$}\label{app:algorithms_ml}

\begin{algorithm}[h!]
\caption{Multilevel-Conditional-Backward Particle Filter with Diffusion Bridges}
\label{mlalg:dtcbpfwithbridges}
\begin{enumerate}
\item \textbf{Input:} 

$l\in\mathbb{N}$,  
$(z_1^{\prime},\dots,z_T^{\prime})$,  $(\mathbf{w}_{[0,1]}^{[l],\prime},\dots,\mathbf{w}_{[T-1,T]}^{[l],\prime})$,  
$j_1,\dots,j_T$, $\theta\in\mathbb{R}^{d_\theta}$, $x_0\in\mathbb{R}^{d_x}$, $N\in\mathbb{N}$, $z_0^{m}=0$, for $m=1,\ldots,N$, proposal density $\phi_k$, for $k=1,\ldots,T$, and initial particles' weights $\tilde{w}_0^{m}=1/N$, for $m=1,...,N$.

\item \textbf{For $k=1,...,T$:} 

\begin{itemize}
    \item Sample, according to \eqref{eq:kernel_pf_mlv}, $(i_k^m,\mathbf{w}_{[k-1,k]}^{[l],m},z_k^m) \sim  \tilde{M}_k^{\theta}(i_k,\mathbf{w}_{[k-1,k]}^{[l]},z_{k})$ for $m=1,...,N$, $m \neq j_k$. 
    \item For $m=j_k$ set $z_k^{j_k} = z_k^{\prime}$, $\mathbf{w}_{[k-1,k]}^{[l],j_k} = \mathbf{w}_{[k-1,k]}^{[l],\prime}$.
    \item Sample $i_k^{j_k}$ according to, for $m=1,...,N$, 
    \begin{equation*}
        \mathbb{P}(i_k^{j_k}=m)= \frac{\tilde{w}_{k-1}^{m}\tilde{R}^{[l,l-1]}_{\theta,k-1,k}(
u_{k-1}^{\star}(z_{k-1}^m),\mathbf{w}_{[k-1,k]}^{[l],{j_k}},u_{k}^{\star}(z_{k}^{j_k}))}{\sum_{q=1}^{N} \tilde{w}_{k-1}^{q}\tilde{R}^{[l,l-1]}_{\theta,k-1,k}(
u_{k-1}^{\star}(z_{k-1}^{q}),\mathbf{w}_{[k-1,k]}^{[l],{j_k}},u_{k}^{\star}(z_{k}^{j_k}))}.
    \end{equation*}
    \item Use \eqref{eq:weights_pf_mlv} to compute $\tilde{w}_{k}^m=\tilde{\mathcal{A}}_{k-1}^{\theta}\left((z_{k}^m,\mathbf{w}_{[k-1,k]}^{[l],m}),z_{k-1}^{i_k^m}\right)$,  for $m=1,...,N$.
\end{itemize}

\item \textbf{Backward Simulation:}
\begin{enumerate}

 \item \textbf{Initialise:} Set $j_T = m$ with probability $\tilde{w}_{T}^{m} / \sum_{q=1}^N \tilde{w}_{T}^{q} $, for $m=1,\ldots,N$.

\item \textbf{For $k =T-1:-1:1$:} 
  \begin{enumerate}
  \item[(a)]\label{step:a_back_ml} Given $(\mathbf{w}_{[k,k+1]}^{[l],j_{k+1}},z_{k+1}^{j_{k+1}})$, compute the smoothing weights
    \begin{align*}
      w_{k|T}^m = \frac{\tilde{w}_{k|T}^m}{\sum_{q=1}^{N}\tilde{w}_{k|T}^q} , \quad \text{for $m = 1,...,N$},
    \end{align*}
    with 
    \begin{equation} \label{ml_smoothing_weights}
    \begin{split}
        \tilde{w}_{k|T}^m = &\tilde{w}_{k}^m\tilde{R}^{[l,l-1]}_{\theta,k,k+1}(
    u_{k}^{\star}(z_{k}^m),\mathbf{w}_{[k,k+1]}^{[l],j_{k+1}},u_{k+1}^{\star}(z_{k+1}^{j_{k+1}})).
    \end{split}
    \end{equation}
 
  \item[(b)] Set $j_k = m$ with probability $w_{k|T}^m$, for $m=1,\ldots,N$.
    \end{enumerate}
\end{enumerate}
\item \textbf{Output:} 
$(z_1^{j_1},...,z_T^{j_T})$, $(\mathbf{w}_{[0,1]}^{[l],j_1},...,\mathbf{w}_{[T-1,T]}^{[l],j_T})$, $j_{1:T}$.
\end{enumerate}
\end{algorithm}

\FloatBarrier
\clearpage

\section{Discretization of the guided proposal}\label{app:scale_shift}

   For the motivations discussed in \cite[section 5]{vd_meulen_guided_mcmc}, instead of discretizing \eqref{eq:aux_SDE}, we discretize the scaled and time changed process $U_t=\frac{v(\tau(t))-X^{\circ}_{\tau(t)}}{\Delta-t}$, where $\tau(t)=t(2-\frac{t}{\Delta})$, $\Delta$ denotes the length of a single observation interval, and $v(t)$ is defined according to \cite[Equation 5.3]{vd_meulen_guided_mcmc}. $U_t$ satisfies 
    \begin{equation}\label{scaled_shifted_proc}
        \begin{split}
        dU_t = & \left(\frac{2}{\Delta}v'(\tau(t))-\frac{2}{\Delta}\mu_{\theta}(\Gamma(t,U_t))+\frac{1}{\Delta-t}(\mathtt{I}_{d_x}-2\Sigma_{\theta}(\Gamma(t,U_t))J(t))U_t\right)dt- \\ &
        \sqrt{\frac{2}{\Delta}}\frac{1}{\sqrt{\Delta-t}}\sigma_{\theta}(\Gamma(t,U_t))dW_t,\quad t\in[0,\Delta),\quad U_0=\frac{v(0)-x}{\Delta},
        \end{split}
    \end{equation}
    with $\Gamma(t,U_t),\:J(t)$ defined in \cite[Equation 5.6, 5.8]{vd_meulen_guided_mcmc}. 
    In practice, we simulate \eqref{scaled_shifted_proc} on a uniform grid, thereby recovering $X^{\circ}$ on a nonequidistant grid. 
    To approximate the scaled Radon-Nikodym derivative, we discretize the integral in \eqref{eq:density} using the time-changed grid. In the experiment in Section \ref{sect:bou_example_mlmc}, we evaluate this integral using the expression in \cite[Lemma 5.2]{vd_meulen_guided_mcmc}. In Section \ref{sect:ncou_example_mlmc}, we directly compute the integrand $L_{\theta,k}$ in \eqref{eq:density} accounting for the time change introduced above. 

\end{appendices}

\end{document}